\documentclass[aps,prd,twocolumn,showpacs,superscriptaddress,nofootinbib,preprintnumbers]{revtex4-2}

\usepackage{graphicx} 

\makeatletter
\def\simgt{\mathrel{\lower2.5pt\vbox{\lineskip=0pt\baselineskip=0pt
\hbox{$>$}\hbox{$\sim$}}}}
\def\simlt{\mathrel{\lower2.5pt\vbox{\lineskip=0pt\baselineskip=0pt
\hbox{$<$}\hbox{$\sim$}}}}
\makeatother
\usepackage{latexsym}
\usepackage{braket}
\usepackage{amssymb}
\usepackage{epsfig,amsmath,graphics,tikz,tikz-feynman}
\usepackage{listings}
\usepackage{color}
\usepackage[dvipsnames]{xcolor}
\usepackage{dcolumn}
\usepackage[table]{xcolor}
\usepackage{slashed}
\usepackage{cancel}
\usepackage{comment,latexsym} 
\usepackage{bm}
\usepackage{booktabs}
\usepackage{verbatim}
\usepackage{dcolumn}

\definecolor{Mahogany}{rgb}{0.62,0.24,0.15}
\definecolor{brightorange}{HTML}{FF7C00}
\definecolor{colorLink}{rgb}{0.7,0,0}
\definecolor{colorCite}{rgb}{0,.7,0}
\definecolor{colorURL}{rgb}{0,0,0.7}

\usepackage[colorlinks=true,linktocpage=true,linkcolor=black,citecolor=colorCite,urlcolor=colorURL]{hyperref}
\usepackage{xspace}
\usepackage{multirow}
\usepackage{titlesec}
\usepackage[bbgreekl]{mathbbol}
\usepackage{bm}
\usepackage{float}
\usepackage{placeins}
\usepackage{afterpage}
\usepackage{footmisc}
\usepackage{breakcites}
\usepackage[most]{tcolorbox}
\usepackage{appendix,bm}
\usepackage{setspace}
\tcbset{highlight math style={enhanced,colframe=green!30!black,colback=white,arc=5pt,boxrule=1.5pt}}

\usepackage{cleveref}

\usepackage{array}
\usepackage{tabularx}
\usepackage{hhline}
\usepackage{hyperref} 

\newcommand{\bea}{\begin{eqnarray}}
\newcommand{\eea}{\end{eqnarray}}
\newcommand{\Isp}{I_{sp}}

\newcommand{\veh}{v_{e}^h}
\newcommand{\vev}{v_{e}^v}

\newcommand{\dotm}{\dot{m}}
\newcommand{\Dv}{D_v}
\newcommand{\Tv}{F_T^v}
\newcommand{\Th}{F_T^h}

\begin{document}
\title{The Lunar Underground eXplorer (LUX) Mission Concept}

\author{Gilly Elor}
\email{gilly.elor@stoneaerospace.com}
\affiliation{Stone Aerospace, Del Valle, TX 78617, USA}

\author{William C. Stone}
\email{billstone@stoneaerospace.com}
\affiliation{Stone Aerospace, Del Valle, TX 78617, USA}

\author{Nathan Bramall}
\email{n.bramall@leidentechnology.com}
\affiliation{Leiden Measurement Technology, Sunnyvale, CA 94089, USA}

\author{Brent C. Christner}
\email{xner@ufl.edu}
\affiliation{Department of Microbiology and Cell Science, University of Florida, Gainesville, FL 32611, USA}
\affiliation{Astraeus Space Institute, University of Florida, Gainesville, FL 32611, USA}

\begin{abstract}
Lunar and Martian lava tubes represent some of the most scientifically compelling yet uncharted frontiers in the inner solar system.  
The protected subsurface environments of lunar caves are expected to provide shielding from radiation, impacts, and extreme thermal fluctuations, potentially preserving a record of lunar conditions dating back billions of years. Additionally, exploring these subterranean voids is a pragmatic approach for establishing long-term lunar (and Martian) human habitats, as they offer future astronauts natural occurring structures for protection against harsh surface conditions. 
However, exploration of these environments presents formidable robotic challenges, including completely unknown  3D topographies, no sunlight, and the limitations of wireless communication imposed by non-line-of-sight attenuation. 
To address these challenges and enable multi-kilometer explorations into an extraterrestrial cave, we introduce the Lunar Underground eXplorer (LUX) mission concept. LUX is a novel, non-polluting propulsively stabilized hovering vehicle designed for autonomous planetary cave exploration. 
When coupled with field-proven terrestrial approaches developed under NASA's Ocean World exploration program, LUX provides a robust mission architecture to enable kilometer-plus subsurface exploration and sustained robotic and human activity beyond Earth. The capabilities of its systems include: six-degree-of-freedom autonomous Simultaneous Localization and Mapping (SLAM) navigation in three dimensional unstructured environments, 
self-deploying fiber-optic waveguides for non-line-of-sight communication and data transfer out of the cave, and optical Power-over-Fiber (PoF) for persistent laser-based power delivery to the exploring vehicle. 
LUX is a SIMPLEx-class lunar mission with an estimated three-year development timeline that advances beyond existing pit or surface-based concepts to explore deep within a lunar cave. 
The proposed mission architecture provides a means to characterize lunar caves, assess their structural integrity, and inform logistics for future lunar bases. 
LUX would support Artemis while enabling groundbreaking subsurface exploration and science, demonstrating technologies to overcome communication and power challenges at future planetary outposts and pave the way for exploring caves and other non-line-of-sight environments on Mars.
\end{abstract}

\maketitle

\section{Introduction}
\label{sec:intro}

\begin{figure*}[t]
\centerline{\includegraphics[width=\textwidth]{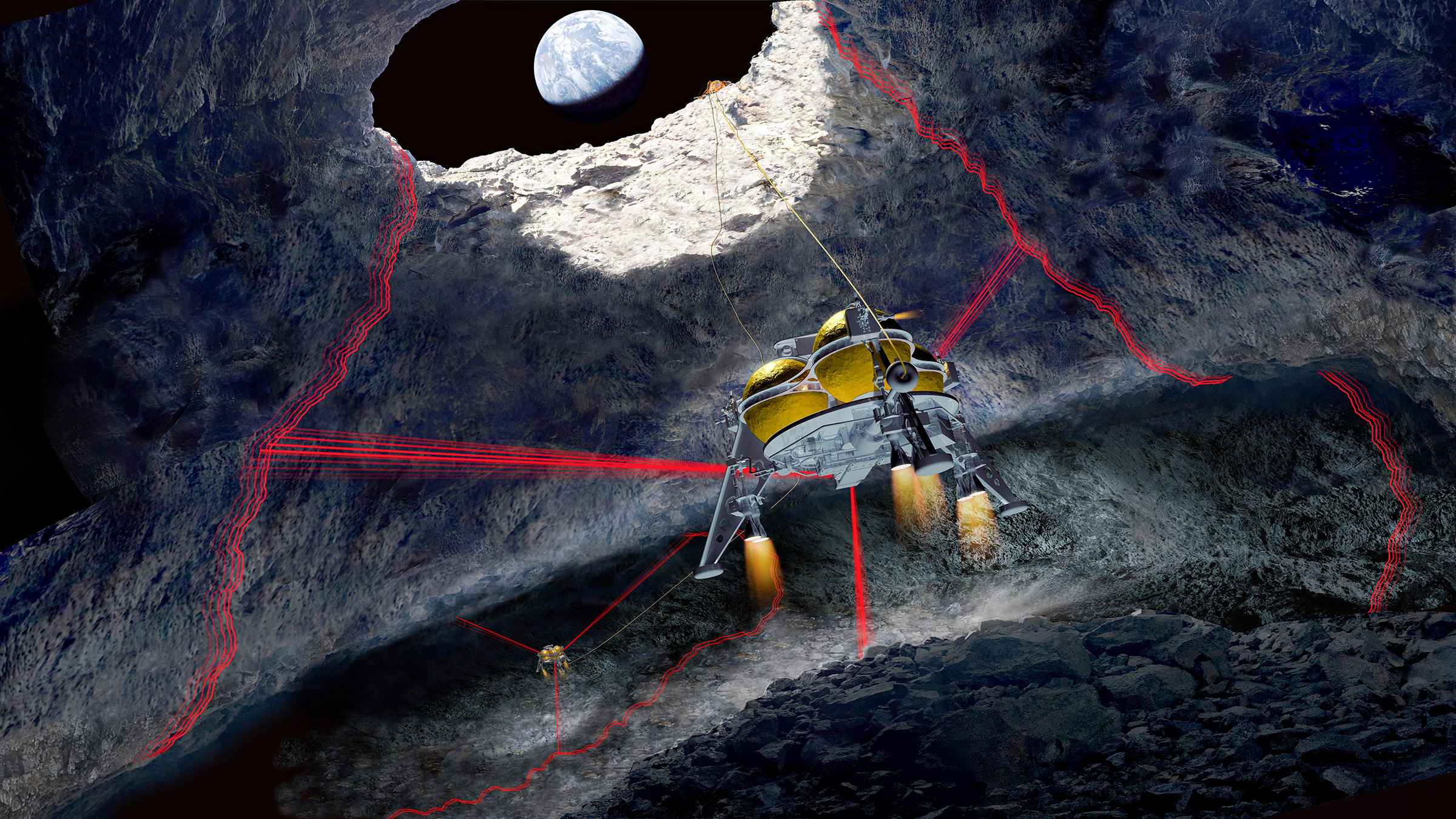}}
\caption{Artistic depiction of the LUX mission underway in a lunar cave skylight entrance to an extensive lunar lava tube. LUX is a drone-like hovering lunar underground exploration vehicle. LUX uses lidar (represented in red) and radar to autonomously map the cave. As LUX explores it pays out an ultra-thin fiber optic wave guide. We posit that LUX has a unique combination of elements to enable kilometer plus explorations into a lunar cave. 
Image $\copyright$ Stone Aerospace, Inc. 2026. }
\label{fig:LUXmission}
\end{figure*}

We propose a robotic Lunar Underground eXplorer (LUX) mission architecture to conduct the first extra-terrestrial cave exploration- an artistic depiction is shown in Figure \ref{fig:LUXmission}. LUX is a culmination of technology that was originally developed through NASA-funded work for Ocean World exploration. We propose to port this technology with the goal of enabling the first extra-terrestrial cave exploration. Through a unique combination of elements, LUX can conduct multi-kilometer explorations into a lunar cave. The LUX mission would enable a broad range of scientific and exploration objectives, laying the groundwork for a sustained human presence on the Moon and beyond. 

Orbital imaging and remote sensing data have identified hundreds of pits on the Moon. None have been explored.  Many of these pits are likely to be skylight entrances to extensive underground caves, believed to result from lunar volcanism and asteroid impact-induced melting of the lunar regolith  \cite{Wagner2}. For instance, the Mare Tranquillitatis pit (MTP), located in the Moon’s Tranquillitatis basin (approximately 350 kilometers north of the landing site of Apollo 11), was first discovered by the SELENE orbiter in 2009 \cite{SELENE} and was later confirmed in Lunar Reconnaissance Orbiter’s (LRO) imagery \cite{Robinson}. The opening of this skylight measures approximately 100 m by 88 m across and 133 m deep, with vertical to overhanging walls and a collapse debris mountain on the sloped floor \cite{Wagner2}. Recent analysis of LRO radar imaging established the presence of a lava tube that appears to extend underground laterally from the MTP \cite{Carrer2024}, thus confirming the first indication of a lunar cave. Other notable Mare skylight pits include the Marius Hills hole, Mare Ingenii Pit, Mare Fecunditatis pit, and the Lacus Mortis Pit; these range from 100-290 meters wide and can reach depths of more than 130 meters \cite{Wagner2}. What exists beyond the skylight entrance of these lunar pits is entirely unknown. However analysis of NASA GRAIL gravity gradient data \cite{Zhu2024Icarus,chappaz2017evidence,Losarcos2026GL1800F}, coupled with structural modeling work \cite{Blair_2017,theinat2020lunar}, suggest the potential for enormous cave passages due to the low lunar gravity and lack of atmospheric erosion; with possible cross-sections up to 1 kilometer wide and hundreds of meters high. 

Planetary lava tubes on the Moon and Mars are one of the most interesting and entirely uncharted targets for science and exploration \cite{losarcos2025lava,sauro2020lava,PotentialOfCaves,feng2024comprehensive,haruyama2012lunar,horz1985lava,coombs1992search}. These subterranean conduits represent a pristine geological archive, protected from 4.5 billion years of asteroid and meteor impacts, thermal extremes, solar and galactic cosmic radiation \cite{zhang2020first}. Consequently, these environments may contain trapped volatiles and preserve vital clues to the formation of the solar system and Earth-Moon system, while also serving as potentially advantageous locations for future human habitats naturally shielded from the harsh surface environment \cite{horz1985lava,coombs1992search}. 

\begin{figure}[t]
\centerline{\includegraphics[width=0.5\textwidth]{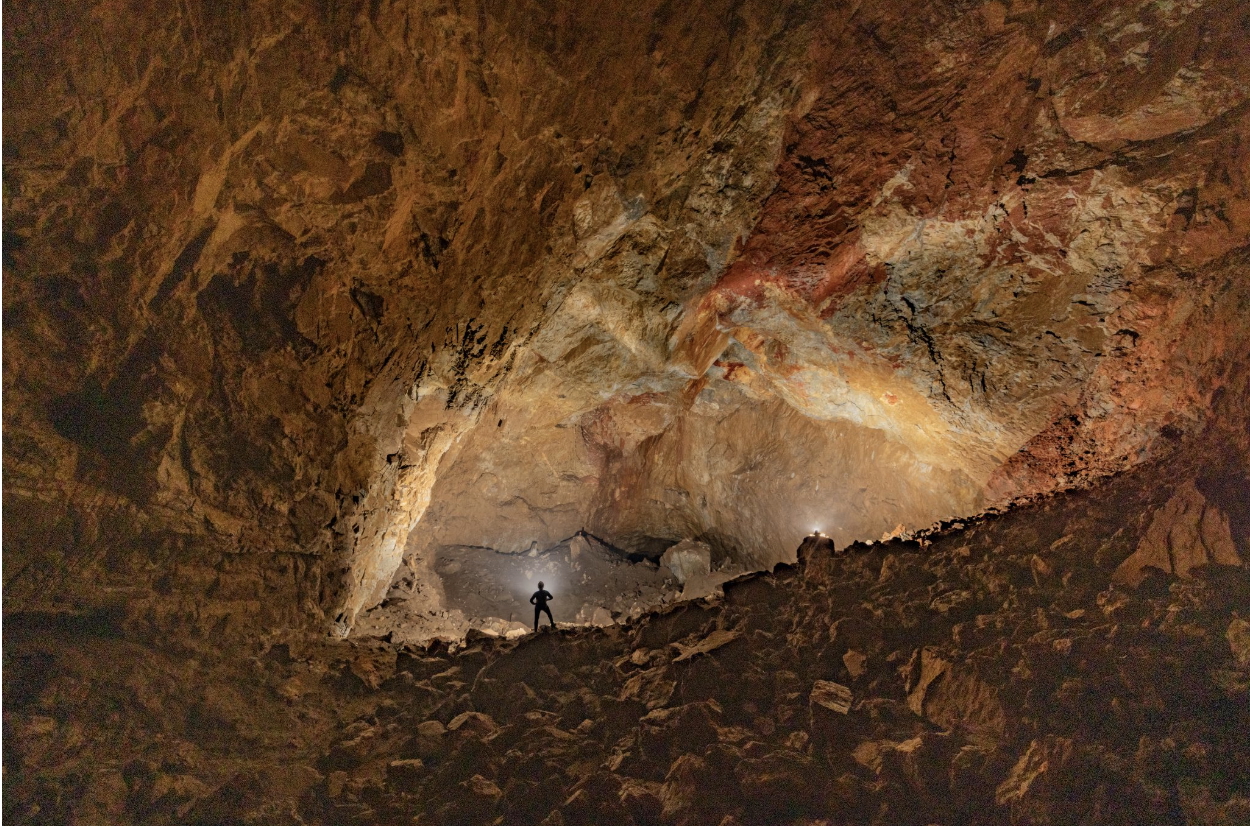}}
\caption{Interior of an extensive terrestrial (limestone) cave in Oaxaca, Mexico illustrating typical extremely rugged terrain. Photo: $\copyright$ Bill Stone / United States Deep Caving Team 2026. }
\label{fig:fig2}
\end{figure}

However, robotic exploration of these environments is severely hindered by the limitations of traditional surface rovers and ballistic hoppers. Lunar lava tubes require vertical descent and present unpredictable terrain and cluttered obstacles—such as vast rock piles, shear drops and ceiling collapses—that defeat wheeled or legged mobility systems. The photograph in Figure~\ref{fig:fig2}, which was taken inside an extensive terrestrial cave, illustrates the  extremely rugged terrain expected inside a lunar cave. Furthermore, exploring deep underground means operating in total darkness and without access to solar power, while the complex cave geometry permanently blocks line-of-sight wireless radio frequency (RF) communication and power-beaming from the surface. Limited communication, unpredictable terrain, and complete darkness necessitate sophisticated autonomy.
 
While a number of missions to lunar pits have been proposed, most focus on accessing the pit and lowering sensors over the edge (e.g., \cite{esa_lunar_caves_cdf_2022,miaja2022robocrane,MoonDiver,whittaker2021skylight}), few have addressed problems of exploration far into the overhead environment where arguably the most interesting data lies. Meanwhile, proposed robotic cave exploration systems employing wheeled or legged locomotion primarily focus on traversing horizontal cave passages, without addressing challenges posed by pit entrances or internal vertical drop-offs. With NASA’s recent selection of the GIMLI PRISM mission, which will use rover-based radar soundings to remotely investigate the Marius Hills Pit for evidence of an extensive cave, now is the time to develop science-driven exploration strategies for the next phase of lunar cave exploration: robotic access, subsurface exploration, and scientific characterization of lunar caves. Furthermore, a recent National Academy Report \cite{nasem2026humanexploration} recommended robotic exploration in lunar caves as a required risk-reducing precursor to human exploration missions in these environments. 

This work details the key technologies that could enable the first extraterrestrial cave exploration and the associated scientific and exploration impact.
This paper is organized as follows: the LUX mission architecture is introduced in Section \ref{sec:LUXoverview}. Section \ref{sec:MissionTech} presents an overview of existing technologies that we propose to leverage to enable the LUX mission. The LUX Mission Concept of Operation (CONOPS) along with the scientific potential of such a mission is presented in Section \ref{sec:missionCONOPS}. Section \ref{sec:MissionClosure} presents a discussion of a  mission simulator and the resulting constraints on design parameters such that the LUX mission closes (including a propellant trade study). The LUX vehicle design and payload are discussed in Sections \ref{sec:design} and \ref{sec:InstrumentPayload}, respectively. Section \ref{sec:impact} presents a  high level overview of the potential impact of the LUX mission and alignment with NASA goals. We conclude in Section \ref{sec:conclusion} with a discussion of the remaining work required to conduct the LUX mission.  

\section{The LUX Mission Architecture}
\label{sec:LUXoverview}
\begin{figure}[t]
\centerline{\includegraphics[width=0.5\textwidth]{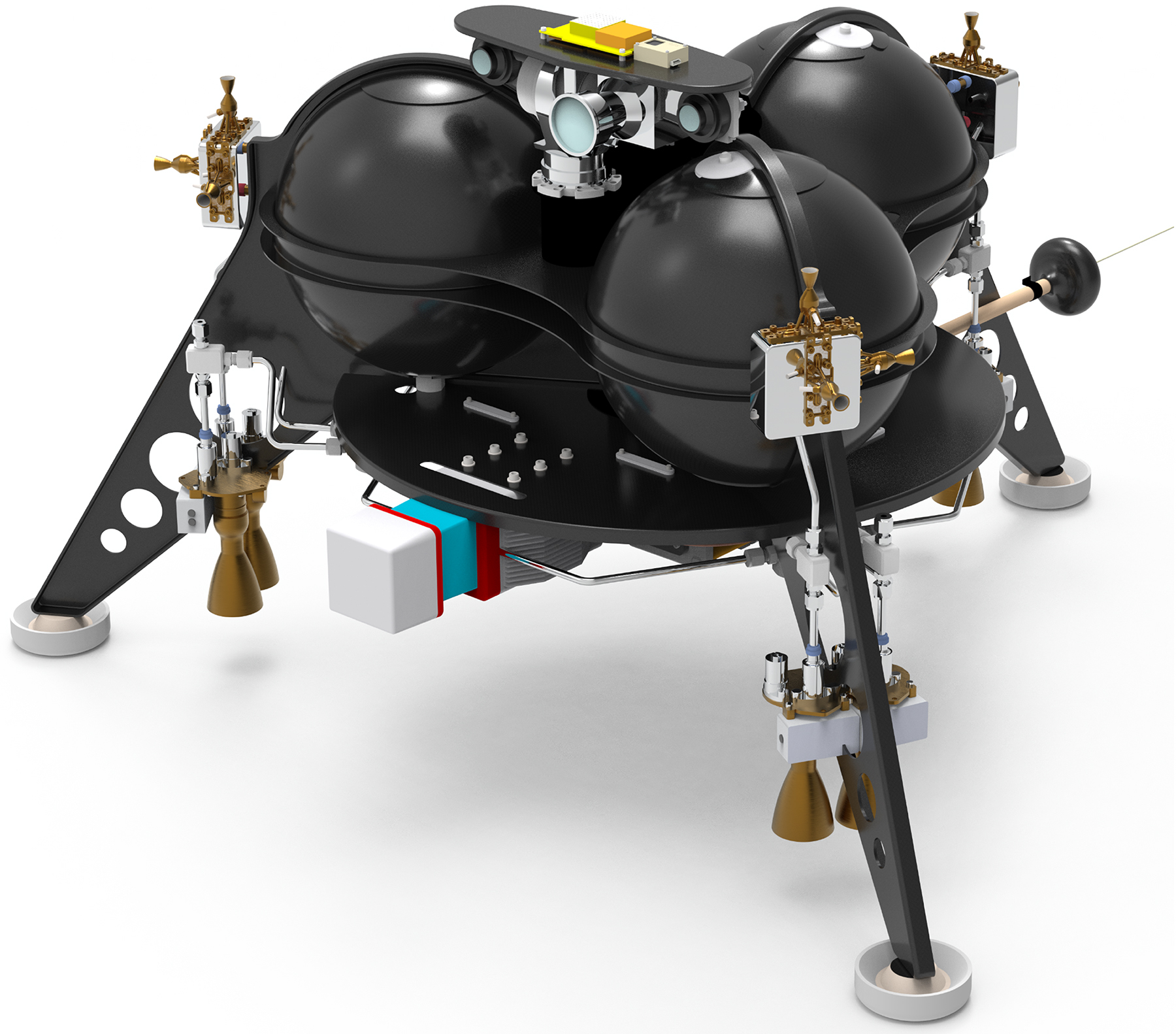}}
\caption{Solid Model of a 50 kg wet mass variant of the LUX vehicle architecture ($\sim$100cm x 65cm). Unique features include redundant attitude and primary hovering thrusters;  3 primary propellant tanks; a pan-tilt science payload gimballing structure (on top of the vehicle); a fiber “stinger” that projects out from the rear of the vehicle and through which the fiber optic data and power link tether is paid out; and the primary mapping and SLAM navigation lidar (blue/red/white object shown mounted below the main circular structural mounting plate). }
\label{fig:LittleLUX}
\end{figure}

To address the challenges to robotic lunar cave exploration discussed above, we propose to explore and map 3D planetary cave environments with a thrust-controlled hovering autonomous vehicle. LUX is a fiber-linked drone-like hovering vehicle powered by green-propellant rocket engines optimized for operation in the lunar vacuum\footnote{The proposed architecture can be ported over to enable Martian-coptor exploration of caves and other non-line-of-site locations on Mars.}--- a solid model of the candidate design is shown in Figure~\ref{fig:LittleLUX}.
%
LUX combines propulsive hovering, continuous environmental scanning and mapping, with fluid navigation to enable exploration in complex underground passages. 

 The LUX architecture spring-boards from 23 years of research and development in terrestrial analog missions utilizing hovering Autonomous Underwater Vehicles (AUVs) exploring unstructured 3D environments---water filled caves and sub-ice exploration. Originally developed for NASA Ocean World exploration, these specialized Stone Aerospace AUVs  navigate and explore unknown environments by using onboard sensors to construct detailed 3D maps of their surroundings in real-time \cite{StoneChap10,richmond2020autonomous,richmond2023field,richmond2025largescale}. To explore extraterrestrial caves, LUX will leverage these proven autonomous navigation and mapping algorithms, adapting them to the lunar environment through the use of optical sensors: Guidance Navigation and Control (GNC) relies on an Inertial Mass Unit (IMU) and mm-wave radar combined with lidar-enabled SLAM navigation.  In this way, LUX can detect and avoid obstacles while maneuvering through unexplored, unstructured, 3D underground labyrinths.  Crucially, LUX is designed to perform these capabilities entirely autonomously, without human intervention, enabling new possibilities for the exploration of previously inaccessible lunar environments.

Like Stone Aerospace AUVs, as LUX explores it pays out an ultra-thin fiber-optic waveguide. This enables three capabilities: non-line-of-sight signal transfer, power delivery, and the possibility of enhanced green propulsion. A fiber data-link allows LUX to maintain continuous communication with, and transmit valuable exploration data to, the surface despite being deep underground. Critically, this ensures that the mission's scientific and mapping data are preserved as they are acquired, even if the vehicle is ultimately lost. Additionally, fiber can be used to send significant optical power to the vehicle where it is converted to electrical power through our previously developed methods \cite{OuterSolarSystem,patent1,patent2}.  For a 1km penetration mission a board-level laser can easily charge a battery to run LUX’s onboard systems. This means that power will never be the limiting factor.

Preliminary LUX vehicle designs indicate a reasonable payload mass budget for a 100-200 kg wet mass vehicle designed for deployment from a Commercial Lunar Payload Services (CLPS) lander\footnote{Discussions with CLPS providers have indicated that, at this time, the maximum realistic CLPS single payload is 150 kg for the fully-integrated LUX vehicle, mounted atop a Blue Ghost lander (with allowance for mission creep).}. In addition to a navigational and mapping instrument suite, environmental instruments include radiation and temperature sensors which are mounted along with a number of specialized optical cameras on a pan-tilt mast. A mission would proceed as follows: once deployed from the lander, LUX reaches a certain altitude, stops and uses its sensors to locate the pit entrance; it then translates to the pit, does another scan, and descends to what it has decided is a safe hovering standoff distance above the breakdown mountain. It scans again, enters the cave and the real exploration begins. When LUX identifies an interesting and safe site, it will land and transition into a stationary scientific observatory— continuous power transmitted from the lander-based laser enables the mission to continue for as long as the lander has power. 

Normally, a mission of this class would use high efficiency hypergolic propellants. However, if released into the cave (due to incomplete reactions or worse an accident), these toxic chemicals could remain trapped, creating a hazard for a future human base. Exploration must minimize contamination and preserve the science it is meant to enable. Hovering and maneuvering must therefore be accomplished with a clean propellant. Mission simulations indicate that kilometer-plus explorations are possible for vehicles fueled with green monopropellants, with range and science payload capacity scaling up with larger vehicles. 

\begin{figure*}[t]
\centerline{\includegraphics[width=\textwidth]{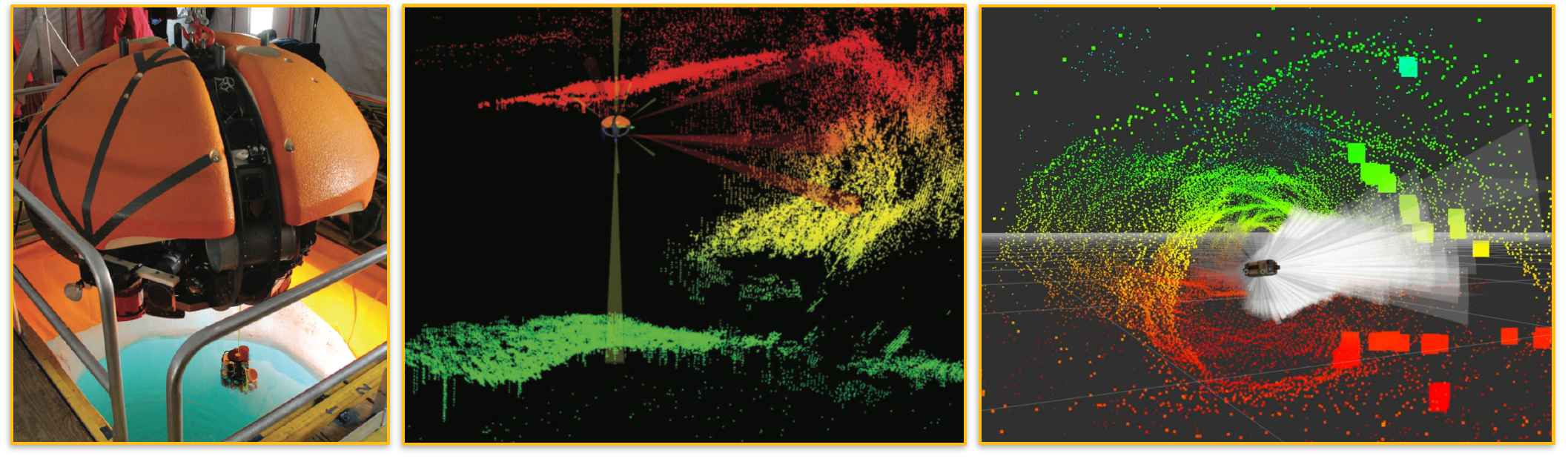}}
\caption{ \footnotesize{\emph{Left}: Stone Aerospace’s ENDURANCE AUV deploying under ice in sub-glacial Lake Bonney, Antarctica \cite{StoneChap10}; Middle: Example 3D situational awareness map created by ENDURANCE of sub-ice cap Taylor Glacier, Antarctica \cite{StoneChap10};  \emph{Right}: How the SUNFISH AUV explores: safe operating volumes are computed from local scans, compositing these volumes determines path planning to achieve the greatest new discoveries in the next computed waypoint cycle \cite{StoneChap10}.} }
\label{fig:fig4}
\end{figure*}

LUX is a potential SIMPLEx-class lunar mission that might be feasible within 3 years from an engineering perspective and would both contribute to the Artemis program while also conducting ground-breaking exploration and science. Subsequent missions in Martian caves and other non-line-of-sight locations (e.g. the bottoms of permanently-shadowed lunar regions - PSRs) will springboard from the LUX mission’s success. 

LUX is an \emph{exploration-leads-science} mission. Our strategy follows half a century of expeditionary cave exploration by LUX mission leaders in the most remote, deepest places yet reached by humans inside Earth \footnote{See https://www.usdct.org/downloads.php}, where the paradigm has always been explore first; map and assess the environment second, noting anomalies that may be worth further investigation; and only then planning science to investigate those anomalies in follow up missions. Through autonomous navigation, high-resolution mapping, and comprehensive environmental characterization, LUX could definitively assess whether the hypothesized vast planetary caves could offer viable, naturally sheltered locations for future human lunar bases.

\section{Mission Enabling Technology}
\label{sec:MissionTech}
The LUX mission architecture shown in Figure \ref{fig:LUXmission} proposes the lunar equivalent of an aerial drone: a propulsively stabilized hovering exploration vehicle equipped with a self-deployed fiber-optic waveguide. This architecture is built directly upon extensive terrestrial analog missions utilizing hovering AUVs designed and built by Stone Aerospace \cite{StoneChap10,richmond2025large}. The shift from remote underwater exploration to deep space exploration is bridged by the necessity to survive and operate in unexplored, unstructured, isolated, extreme environments. We can rapidly accelerate the LUX mission by transferring successful field-proven autonomy software architectures from deep-ocean, flooded caves and sub-ice exploration to lunar cave exploration – with a requisite swapping of analogous sensors, actuators, and propulsion systems, and with attention paid to the different environmental considerations (e.g. radiation tolerant avionics and thermal shielding). The LUX design hinges on three key technologies ported from our AUVs that enable this mission.

\subsection{Hovering Autonomous Exploration in Unstructured 3D Environments}
\label{subsec:fullyauton}
While there are several NASA centers and companies developing wheeled lunar rovers and hoppers (notably JPL's recently proposed MoonFall hoppers) – effectively lunar landers that move on ballistic trajectories – we posit that this mobility approach cannot enable exploration in a lunar skylight pit, nor are hoppers capable of significant penetration into the lunar cave that may lie beyond. While a complete trade study of lunar cave robotic approaches is the subject of ongoing work, we comment here briefly on this claim above before introducing our proposed solution.   
 
\subsubsection{Existing Lunar Surface Mobility Solutions} 
Aside from vertical skylight entrances, even wheeled rovers equipped with sophisticated rocker-bogie suspension systems, such as those currently operating on Mars, are incapable of traversing the extreme terrain rugosity characteristic of breakdown floors in typical cave systems (see, e.g., Figure \ref{fig:fig2}). 
Such environments often contain precariously balanced, truck-sized boulders that can be destabilized by disturbances involving forces of only a few kilograms-force, as well as abrupt vertical drops and rises spanning many meters. These same conditions also render legged robots unsuitable for traversing such terrain.

Although ballistic hoppers (both propulsive and mechanical e.g. \cite{Mittelholz2024,Mittelholz2024LunarLeaper,Kolvenbach2024,mittelholz2026lunarleaper}) share many of the operational subsystems employed by LUX, their operation relies on two critical assumptions that we claim are fundamentally incompatible with 3D labyrinthine underground environments. First, they assume unobstructed space in all directions to accommodate arbitrary ballistic trajectories and, second, assume the availability of suitable landing sites at all potential touchdown points. Furthermore, hoppers can make use of star trackers and optical image mapping for GNC. None of these are valid underground. The proposed LUX GNC and behavioral autonomy systems form a radical departure from prior thinking about lunar vehicles.

\subsubsection{The LUX Lunar Sub-Surface Mobility Solution}
When communication delays, unpredictable terrains, or strict mission timelines prohibit human-in-the-loop driving, robotic systems must recognize and exploit opportunities in unknown environments autonomously. As will become clear in the discussion below, the entire active maneuvering portion of the LUX mission will be over in approximately 12-20 minutes. Any attempt at ``pilot override'' in this scenario would inevitably result in mission failure and loss of the vehicle. 
The LUX mission concept builds on 23 years of NASA-sponsored field experience at Stone Aerospace in the development, deployment, and operation of analogous vehicles in unexplored sub-ice and subterranean environments \cite{StoneChap10}. The cave-proven behavioral autonomy code \cite{richmond2020autonomous,richmond2023field,richmond2025largescale} for these vehicles can be ported to LUX.  

The LUX vehicle will leverage 6-DOF hovering capabilities and lidar-based SLAM to navigate completely unmapped planetary cave environments. This capability is directly ported from the successful field deployment of fully autonomous exploration behaviors of Stone Aerospace in sub-ice and underwater cave networks \cite{StoneChap10,richmond2025large}. To map highly irregular environments without prior models, Stone Aerospace AUVs employ a 3D SLAM system utilizing an evidence grid to represent the probabilistic occupancy of volumetric space. The DEPTHX vehicle \cite{StoneChap10} (Figure~\ref{fig:fig4}, left) utilized 54 narrow-beam sonar elements distributed over a 4-$\pi$ steradian viewing angle to create a continuous 3D point cloud of its surroundings (Figure~\ref{fig:fig4}, middle). The SLAM backend employed a Rao-Blackwellized particle filter, where each particle represented a unique vehicle trajectory and the corresponding map, allowing the vehicle to continuously close loops and correct dead-reckoning drift in entirely unknown hydrothermal springs \cite{StoneChap10,fairfield2007field}.

More recently, autonomy was advanced for the SUNFISH AUV, a compact 6-DOF hovering vehicle specifically developed to explore unstructured labyrinthine 3D environments \cite{StoneChap10}. In 2016, SUNFISH became the first autonomous robot to navigate the complex underwater cave systems of a karst spring in Florida. SUNFISH autonomously computes safe operating volumes from its local scans, compositing these volumes to determine new feasible connections for path planning. To explore new areas, the vehicle evaluates a value function that weighs moving towards a generalized goal against exploring novel frontiers and preserving energy (Figure~\ref{fig:fig4}, right). In 2019, SUNFISH autonomously mapped several previously unexplored underwater caves in Namibia, including Dragon’s Breath Cave – site of the world’s largest subterranean lake. SUNFISH generated highly detailed maps, navigating far beyond the limits of human divers. 

For LUX, we will adapt these sensor-fusion, SLAM, hazard-avoidance algorithms and exploration behaviors from acoustic sonar to lidar and mm-wave radar. The radar sensor will assist with obstacle avoidance routines in the event of lidar sensor degradation, which is anticipated near the pit entrance. Although minimal to no dust is expected far within the overhead cave, lunar dust will still be present in the pit entrance. Interactions between this dust and LUX’s exhaust plume — which are the subject of ongoing investigation — are expected to interfere with lidar measurements, making radar a necessary complementary sensing modality.

By adapting terrestrial robotic mobility solutions for exploration of overhead, water-filled environments, the LUX vehicle will be able to fly smoothly through an extraterrestrial cave, execute non-ballistic trajectories through restrictions and down vertical drops, avoid complex breakdown blocks, and create high resolution maps of the sub-selenean frontier without any human intervention. 

\subsection{Non-Line-of-sight Communications and Data}
\label{subsec:NLS}
In both terrestrial subterranean analog environments and planetary caves, standard radio frequency wireless communications are physically blocked by the surrounding rock. To guarantee a persistent data link without line-of-sight, the LUX architecture utilizes a physical fiber-optic waveguide deployed directly from a spooler on the LUX exploration vehicle. This approach is founded on decades of successful field deployments with Stone Aerospace AUVs utilizing self-deploying fiber-optic data links in extreme environments. Using a vehicle-mounted fiber spooler allows the robot to lay the fiber ``on the fly'' in a low-tension state, ensuring that the tether does not drag/snag over sharp rocks, tangle in complex geometries, or impede the vehicle’s maneuverability.

\begin{figure}[t]
\centerline{\includegraphics[width=0.5 \textwidth]{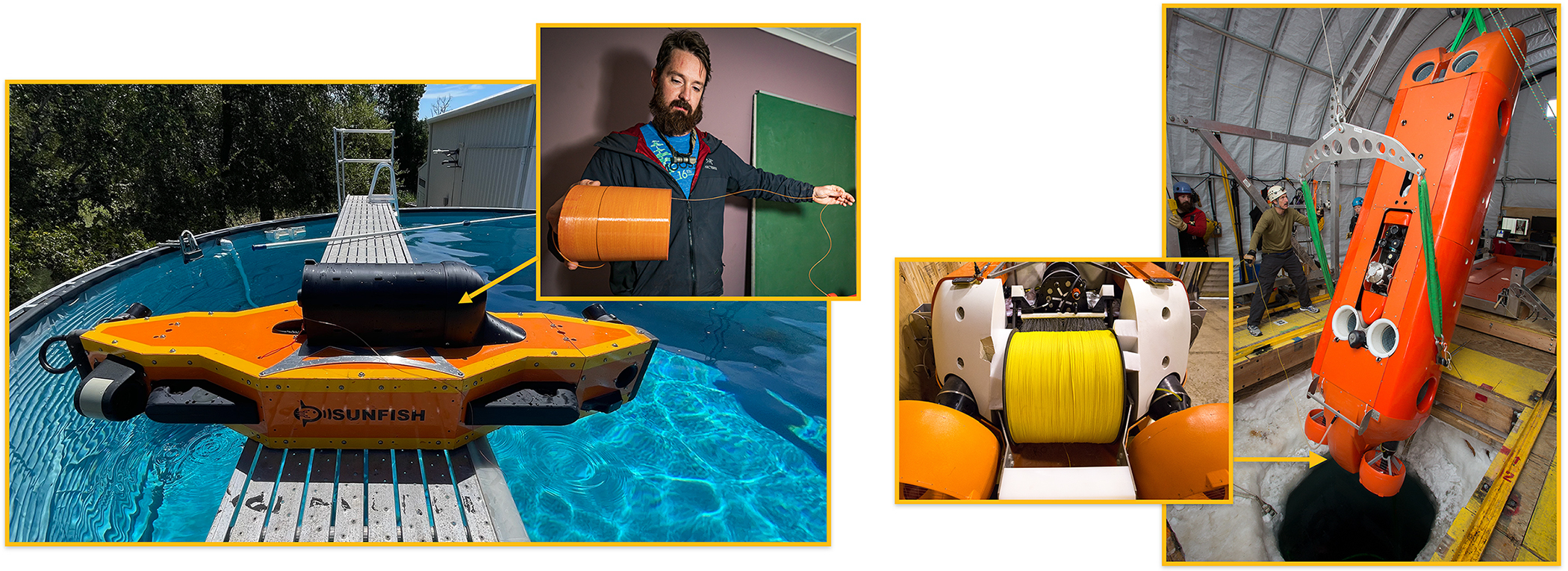}}
\caption{\footnotesize{\emph{Left}: Stone Aerospace’s SUNFISH autonomous infrastructure inspection vehicle utilizes an 8 km axial fiber spool for data communications. \emph{Right}: a 15 kilometer fiber drum was carried by  ARTEMIS, the vehicle which conducted the first fully autonomous exploration beneath the Ross Ice Shelf in Antarctica.}}
\label{fig:fig5}
\end{figure}

In 2007, Stone Aerospace's DEPTHX vehicle autonomously explored the Cenote Zacatón (the world’s deepest hydrothermal karst spring) to a depth of 335 m utilizing a 1 km fiber-optic link \cite{StoneChap10}. Similarly, the ENDURANCE AUV – also a hovering system – utilized a 2.5 km data fiber to relay three-dimensional chemistry maps from beneath the ice cap of West Lake Bonney in Antarctica\cite{StoneChap10}, as shown in Figure \ref{fig:fig4}. Most remarkably, the Stone Aerospace ARTEMIS vehicle (Figure \ref{fig:fig5}) carried a self-deploying 15 km fiber-optic data link while conducting the first autonomous missions beneath the Ross Ice Shelf in Antarctica \cite{StoneChap10}. During these missions, this ultra-thin (1.5 mm diameter) tether allowed for 2 Gbps data feed-back on mission progress, spatial mapping, and environmental conditions. Today this continuous fiber connection enables supervised autonomy for the SUNFISH commercial AUV\cite{StoneChap10} as it autonomously maps underwater conduits with ranges of up to an 8 km radius from mission control.

For the LUX mission, a thin, robust optical waveguide fed from an on-vehicle spooler will connect the hovering robot back to the surface CLPS lander at 2 Gbps for subsequent storage and relay to Earth via the Deep Space Network (DSN). This enables continuous, high-speed data transmission out of the cave, allowing a lander to store and later relay high-resolution spatial and environmental telemetry back to Earth asynchronously (the data rates that will be generated during active LUX mobility will significantly exceed DSN achievable rates). The continuous link fundamentally changes the risk posture of the mission; even if the vehicle is eventually lost in the cave, all scientific and mapping data acquired will have already been securely transmitted to the surface.

\begin{figure*}[t]
\centerline{\includegraphics[width=\textwidth]{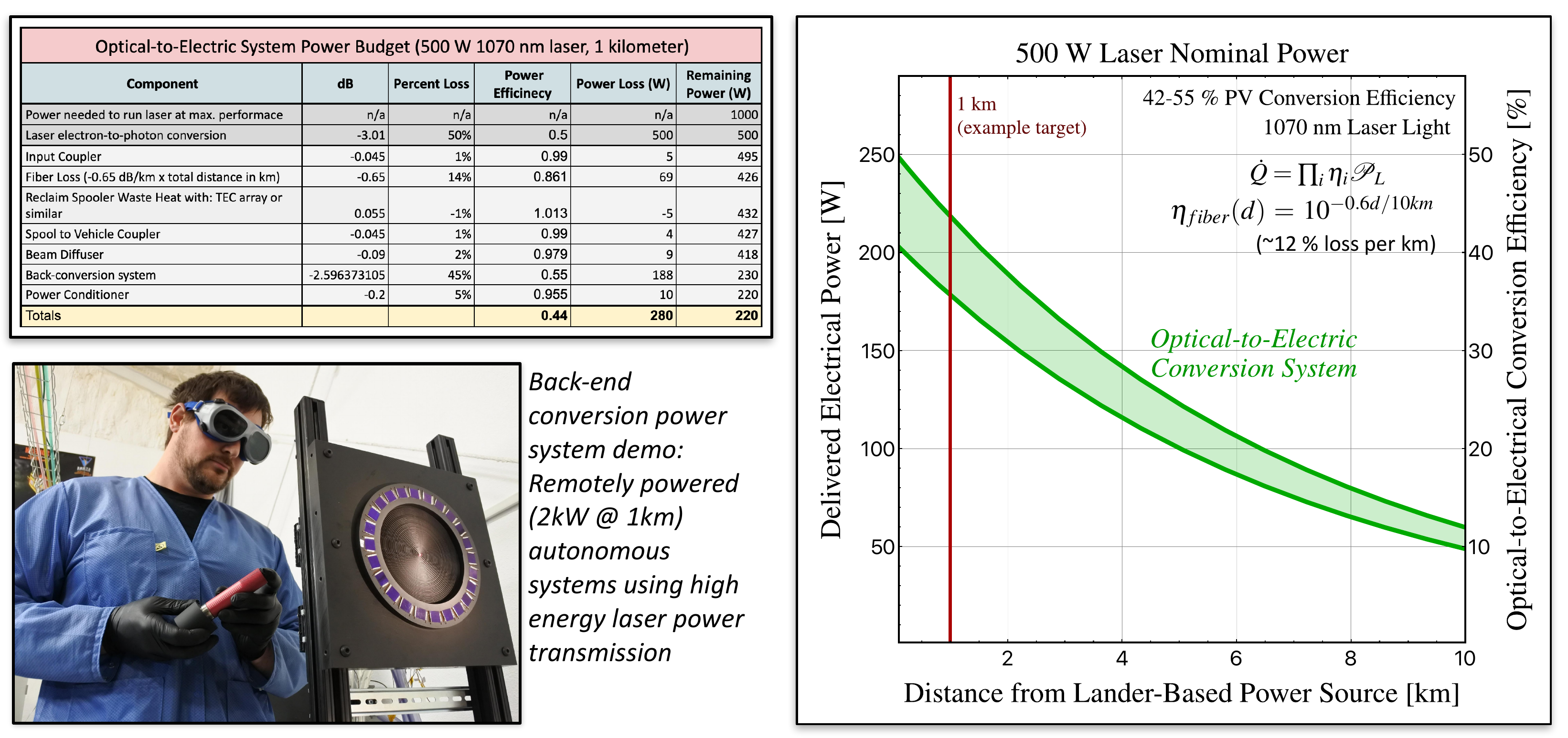}}
\caption{\footnotesize{\emph{Bottom Left}: Back power conversion test of laser optical energy conversion to electricity using space-rated photovoltaic cells \cite{spindle};  \emph{Top Left}: Attenuation table accounting for power losses between the lander and LUX; \emph{Right}: plot of overall power received at the vehicle as a function of range from the lander in kilometers.  }}
\label{fig:fig6}
\end{figure*}

\subsection{Non-Line-of-Sight Optical Power Transmission}
\label{subsec:PoF}
Traditional high-energy batteries are too massive for the required mission durations, and solar power is completely unavailable underground. Furthermore, standard electrical tethers become prohibitively heavy and rigid over even short distances (the mass of insulated conductive wires is about $\sim$15 kg/km). The LUX mission will use laser Power-over-Fiber (PoF), where a multi-kilometer fiber-optic tether ($\sim$ 0.4 kg/km) delivers continuous laser optical power from a lander-based laser directly to an autonomous vehicle, where it can be converted to electrical power to run LUX’s onboard systems.

The invention and practical implementation of this technology have already been proven in terrestrial cryogenic and sub-ice robotic missions. Through the NASA-funded VALKYRIE project  \cite{Stone2018Valkyrie,OuterSolarSystem,patent1,patent2,spindle}, the practical transmission of 20 kW of 1070 nm laser power over a 1 km spool of fiber was successfully demonstrated. During subsequent work \cite{spindle}, high-power space-rated photovoltaic (PV) optical-to-electrical laser power conversion was demonstrated  (bottom left of Figure~\ref{fig:fig6}). Using only 825 watts of input laser power, sufficient continuous electrical power was generated and used to remotely power AUV thrusters over a one-kilometer fiber tether  \cite{Stone2018Valkyrie,OuterSolarSystem}.

For LUX, this means power will never be the limiting factor for subsurface operations. As LUX explores, it will autonomously identify safe and interesting sites. It will then land and initiate scientific observations. While idling, fiber switches will direct the laser PoF to the PV array, recharging a modest accumulator to power the vehicle’s avionics, instruments, and subsequent flight segments.

Optical power transmitted over fiber and back-converted to electricity will experience losses. These will manifest as waste heat that must be managed or ideally reclaimed and utilized. Use-able electrical power $\mathcal{P}_{elec}$ delivered to LUX can be expressed as a product of losses, $\eta_i$, along each component of the system: $\mathcal{P}_{elec} = \prod_i \eta_i \mathcal{P}_{0}$, where $\mathcal{P}_0$ is nominal\footnote{State-of-the-art commercially available fiber lasers currently achieve up to 50$\%$ wall-plug efficiency at high power levels while maintaining excellent beam quality and thermal performance.} laser power. Various estimated losses are shown in the Table on the left side of Figure~\ref{fig:fig6}.  Laser power traveling through fiber will experience losses (measured in dB) as a function of fiber length \emph{x}, namely  $\eta_{fiber} (x) =  10^{- x\, \beta /10}$. For 1070 nm ytterbium-doped fiber laser light propagating in silica, the loss is $\beta = 0.63\,dB/km$ --- about 12$\%$ per kilometer. Additional small losses are incurred due to fiber couplers and splicing. At the distal end, the Gaussian beam emerging from the fiber is first collimated and then directed through a plano-concave diverging lens, which expands the beam into a cavity containing a PV array. The optical system is designed to match the expanding beam profile to the cavity geometry, thereby ensuring uniform illumination of the PV array to minimize losses and thermal hot-spots. 

For illustration, the table in Figure~\ref{fig:fig6} shows a breakdown of the power losses and estimated power delivered 1 km away from the laser power source. 
The plot on the right of Figure~\ref{fig:fig6} shows the estimated cumulative losses and delivered optical power as a function of fiber spool length for a 500 W nominal laser power 1070 nm fiber laser.  The shaded bands represent a variation in PV efficiency ranging over 40-55$\%$. The delivered electrical power is more than sufficient to power LUX's onboard systems as will be discussed further below. The fiber spooler and PV cells will require active cooling. Waste heat could potentially be recovered and redirected for other applications through a regenerative thermal management system (e.g., heat pipes), although this would introduce additional mass and system complexity.

\begin{figure*}[t]
\centerline{\includegraphics[width=\textwidth]{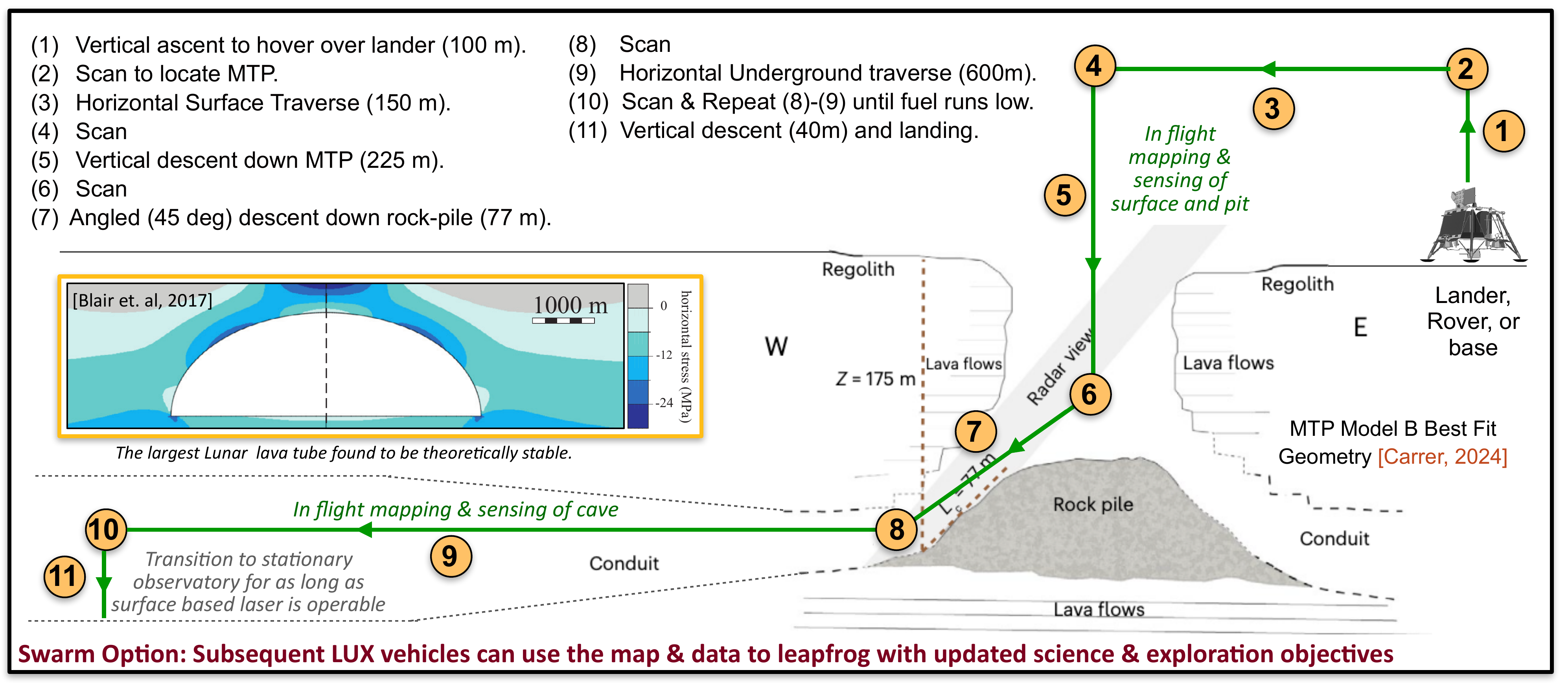}}
\caption{LUX Mission CONOPS with pit and rock-pile geometries taken from \cite{Carrer2024} and anticipated tunnel size and geometry based off structural stability modeling results of \cite{Blair_2017}.  Steps 1-4 can be done with the collaboration of a CLPS lander. The most critical move of the mission is Step 7 where LUX must descend down the rock-pile slop and transition from the pit into the anticipated cave.}
\label{fig:fig7}
\end{figure*}

\section{The LUX Mission Concept of Operation (CONOPS)}
\label{sec:missionCONOPS}
The LUX mission architecture involves several phases consisting of in-flight mapping and sensing, and cumulating in sustained environmental sensing after landing far inside the lava tube. Figure~\ref{fig:fig7} illustrates the sequence of expected propulsive maneuvers the LUX vehicle will execute while exploring, for instance, the MTP. Estimated pit and debris pile size and geometry are taken from the best fit model to LRO mini-RF radar scan data \cite{Carrer2024}. The mission proceeds as follows: one (or several) LUX vehicle(s) deploy from a CLPS lander. The LUX vehicle reaches a certain altitude, hovers in place, and performs a spherical scan to locate the pit entrance. It then translates over to the centerline of the skylight, scans, and descends to what it has autonomously identified to be a safe hovering standoff distance above the breakdown mountain. It scans again before descending down the rubble pile and into the overhead cave, where it commences exploration and mapping of the tunnel while performing obstacle avoidance scans. The underground flight segment assumes a large, laterally extensive, pancake-like tunnel geometry, consistent with lunar lava tube structural stability modeling \cite{Blair_2017}. Such modeling suggests that the Moon's low gravity and lack of atmospheric erosion could permit the formation and long-term stability of enormous underground passages, potentially reaching up to a kilometer in width, hundreds of meters in height, and several kilometers in length \cite{Blair_2017}. The vehicle will be equipped with a long-range lidar unit and mm-wave radar to conduct obstacle avoidance in the presence of dust-plume interaction that will inevitably be present in the pit entrance. Before propellant reserves are depleted, LUX will identify a safe landing site and transition into a scientific observatory. Data will be transmitted to the lander via the fiber-optic link, and to Earth via lander telemetry. Laser-delivered optical power will allow continuous battery recharging. 

\subsection{Mission Segments}
Surface flight segments, Steps 1–4 in Figure \ref{fig:fig7}, could be performed in collaboration with a CLPS provider using machine vision to correlate downward-facing camera imagery with LRO orbital imagery. LUX could build on this approach by integrating vision-based navigation with onboard lidar mapping, autonomous exploration, and path planning to refine its position, navigate to the MTP, and confirm precise alignment over the target. 

Once past Step 4, there will be no ground truth imagery and vision-based navigation will fail. All trajectories and way-points (auto generated by LUX) beyond Step 4 require real-time obstacle avoidance that will simultaneously attempt to maintain LUX in the center of the shaft or horizontal conduit while ensuring that a minimum stand off range is maintained from the pit/tunnel walls, ceiling and floor. Given lidar's line-of-sight limitations, the vehicle must periodically pause to generate a full 4-$\pi$ steradian 3D map and identify the path that maximizes new exploration information while pursuing a limited set of high-level goals e.g. prioritizing exploration directions aligned with the largest subsurface anomaly indicated by orbital gravimetry. A key mission unknown is the number of scans required in Step 7 for LUX to safely navigate from the pit to the overhead cave in Step 8.
We emphasize that the MTP (and similar skylight entrances) is a stoping collapse pit where a rock strata weakness leads to the collapse of an otherwise uni-directional subsurface lava tube. The degree to which the fallen debris mountain blocks access to the main lava tube remains a completely unknown factor until LUX scans it for the first time. We evaluate the effect of transition complexity further below. 

The mission from Step 8 onward is controlled entirely by the remaining propellant and situational awareness scans will be limited to approximately the maximum range of the mapping lidar (currently 600-1,800 m depending on the software-selectable laser pulse repetition rate). As propellant reserves deplete, a sub-function in the onboard code will begin searching for a suitable site for the vehicle to land and commence long-term environmental monitoring. Laser PoF will recharge a small accumulator battery that can run the instrument payload for the duration of the survival of the CLPS lander. 

\subsection{Science CONOPS}
\label{subsec:ScienceCONOPS}
While the primary objective of LUX is to explore and map the MTP and its accessible subsurface extent, its architecture offers opportunities for complementary scientific investigations during missions. Some of these investigations are accomplishable using the same instruments required for navigation and mapping, while others could be accommodated by the addition of low-mass sensors, where payload and operational constraints permit. The scientific opportunities associated with each mission segment are considered below.

\subsubsection*{Surface Flight} 
Although dedicated rover missions are better suited to detailed surface investigations, measurements acquired opportunistically during the LUX surface traverse could establish valuable reference datasets for comparison with observations made underground. Imaging and, potentially, measurements of mineralogy, gravity, magnetic fields, and subsurface structure could provide geological context for interpreting subsurface observations and orbital remote sensing data. Proximal observations of the pit rim and descent breakover slope, where terrain instability may preclude rover access, could also inform engineering assessments of future cave access infrastructure. 

\subsubsection*{Descent into the Lunar Pit}
The scientific value of lunar pit exploration, particularly for investigating exposed stratigraphy and geological features, has been highlighted in several proposed pit missions and studies in the literature \cite{esa_lunar_caves_cdf_2022,miaja2022robocrane,MoonDiver,whittaker2021skylight}. High-resolution imaging and compositional analyses of exposed strata could provide insights into lunar volcanic history, including the emplacement and evolution of successive lava flows. Controlled flight through the pit would provide access to geological exposures that are otherwise difficult to investigate using conventional surface mobility systems. Interbedded paleoregolith deposits, if present, could be identified as potential targets for future investigations of solar activity, cosmic ray exposure, and Earth–Moon system evolution.

\subsubsection*{Underground Flight}
The scientific opportunities that most clearly distinguish LUX from surface exploration missions arise upon ingress into the cave. Beyond establishing the existence, dimensions, and accessibility of subsurface voids, lidar and imaging data could constrain the processes responsible for their formation and evolution. Observations of erosional features, roof fractures, flow structures, and internal stratigraphy could help distinguish competing mechanisms of lava tube formation (e.g., thermal erosion versus crustal inflation), reconstruct paleoflow directions, and identify evidence of successive lava emplacement events. Relating internal cave geometry to skylight dimensions could also improve interpretations of similar features identified from orbit.

Identification of preserved volcanic structures, such as lava stalactites \cite{varnam2024composition}, and mapping of fractures and collapse features would provide insights into lunar volcanism and the structural integrity of cave walls and ceilings. Compact environmental sensors could characterize gradients in temperature and radiation exposure with increasing distance from the skylight, quantifying the natural shielding afforded by the surrounding rock and informing assessments of the cave's suitability for future human activity.

\subsubsection*{Stationary Underground Observatory}
Following completion of the subsurface traverse, LUX could transition into a stationary observatory, operating for as long as the lander can supply power via the fiber-optic tether. Extended monitoring of temperature and radiation over one or more lunar diurnal cycles could establish the degree of environmental stability and shielding afforded by lunar caves.

The relative isolation of these environments from surface weathering processes also raises questions about their potential to preserve records of lunar volcanism and the delivery of extraterrestrial organic and volatile compounds over geological timescales. Where payload constraints permit, compact spectroscopic instruments could investigate cave mineralogy and the occurrence of organic and volatile species. Although volatile accumulation may be limited in equatorial maria caves \cite{
wilcoski2023thermal,horvath2022thermal}, polar caves could present substantially different preservation environments. Prior to extensive human exploration, such investigations could also establish baseline inventories of naturally occurring organic compounds and abiotic chemical signatures, providing reference datasets for planetary protection and future extraterrestrial life-detection investigations.

Across all mission segments, propellant selection and characterization of exhaust products and plume-induced dust mobilization warrant consideration, both to minimize interference with onboard measurements and to preserve the scientific value of lunar subsurface environments for subsequent investigations.

\section{Mission Closure}
\label{sec:MissionClosure}
Is the LUX mission feasible? This question was addressed by developing a 2D mission simulator that calculates the fuel cost and duration of each segment of the LUX mission, summarized in Figure~\ref{fig:fig7}, while floating the vehicle wet mass, dry mass and propellant specific impulse, $\Isp$. This enabled the LUX mission to be analyzed for a number of alternative $\Isp$ propellants. Several vehicle size classes were considered, initially starting with a 50 kg PRISM-class vehicle (about 1 m in diameter by 63 cm tall) up through a 200 kg SIMPLEx-class vehicle. As discussed above, a variable $\Isp$ analysis was necessary since traditional hydrazine-based bi- and mono- propellants could contaminate the cave and endanger future science and habitability. This remains an open dialectic. Importantly, as will be discussed further below, our calculations indicate that the current LUX mission is \emph{not} possible using pure inert  cold-gas propellant regardless of overall vehicle mass. For example, using cold gas $N_2$ propellant (stored in carbon tanks at ultra-high pressures) the mission would be limited to a total of about 4 minutes of hover time in lunar gravity - this is insufficient for a multi-kilometer penetration mission. 

Novel methods for achieving mission enabling performance of cold-gas thrusters is the subject of a NIAC Phase I study \cite{NIAC}. For near future approaches, we also investigated newly developed higher-$\Isp$ “green” monopropellants \cite{aerospace8010020} that have more environmentally friendly reaction products and are amenable to near complete propellant catalytic decomposition to inert products. The tradeoffs in propellants, both to achievable range, as well as their possible effects on science payload instruments were investigated. The vast majority of the propellant in all cases is expended in the process of maintaining hover control; inert gas could still be effectively used for ACS (attitude control systems), although horizontal motion is best achieved by a higher $\Isp$ propellant, as we show below.

\subsection{Maneuver Simulation:  Hover, Transit, and Obstacle Avoidance}
Unlike ballistic hoppers, thrust control is necessary for obstacle avoidance and mapping.  Maneuvering will be accomplished through Pulse Width Modulation (PWM) for station keeping or vertical thrust during angled traverses. In PWM, the average thrust, $T_{ave} = D(t) T$, is modulated by controlling the duty cycle $D(t) = t_{on}/\tau \in \left[0,1\right]$, where $t_{on}$ must be greater than the minimum time scale for opening/closing the valve controlling propellant flow to the thruster. This control method is well established (and has been successfully demonstrated e.g., with the Perseverance rover ``Sky Crane" landing on Mars). Furthermore, various works have considered PWM in the context of green mono-propellant thrusters e.g., \cite{choi2021dalbit1,Choi2025}.  Small oscillations will be introduced by PWM, making it unsuitable for horizontal motion. For vertical ascent/descent, rotational scanning, and horizontal thrust, a simple continuous “fully on / fully off” control will be the most fuel-efficient strategy. This is representative in our equations below, by weighting the nozzle's fixed thrust by $u \in \left\{ 1, \, 0 .\, -1 \right\}$, for acceleration, cruising, and deceleration phases respectively. 

To estimate fuel requirements and mission duration for a representative penetration into the MTP, a two-dimensional simulator of the LUX mission was created in a Mathematica notebook. For a given vehicle wet mass, horizontal and vertical thrust and thruster $I_{sp}$, desired penetration into the lava tube the simulator calculates the (fuel minimizing) trajectory, fuel cost and duration of each mission segment shown in Figure~\ref{fig:fig7}. This is done by solving the rocket equation which relates $I_{sp}$ to thrust $F_T$, propellant mass flow $\dot{m}$, and nozzle exit velocity $v_e$ (through an area $A_e$): 
\bea
F_T = \dot{m} v_{e} + (P_e - P_a) A_e\,.
\eea
For optimized expansion in vacuum (vanishing exit pressure $P_e$ compared to the stagnation pressure), the specific impulse is approximately  $ I_{sp} \simeq v_e/ g_0 = F_T / \dot{m}$, defined with respect to $g_0 = 9.8 m/s^2$, Earth's gravitational acceleration.

\subsubsection{Common Maneuvers}
We now summarize how the fuel consumption and segment duration are calculated for each class of maneuvers. In all cases, thrusting is chosen to minimize fuel consumption while also reducing risk for a given segment. 

\vspace{0.08in}
\noindent \textbf{Hovering at a fixed altitude} requires that the total vertical thrust $\Tv \geq m(t) g$, in lunar gravity $g = g_0/6$. Here we take $\Tv$ to be fixed (e.g., specified by the thruster manufacturer) and the sum of the thrust for $N_v$ vertical thrusters.  The thruster design must therefore allow the duty cycle to be varied such that $D_v (t)  = m (t) g / \Tv$. Throughout this analysis, we assume that this control is possible and will later use this as a design specification for the thruster minimum impulse bit.  The fuel consumed while hovering as a function of time is then simply found by equating $\dot m \vev$ to the average vertical thrust $\dotm \vev = \Dv (t) \Tv = - m(t) g$ and integrating to yield the familiar expression: 
\bea
m_{hov}(t) &=& m_0 \,e^{-g \, t/ \vev}\,,
\label{eq:hov}
\eea
where $m_0$ is the initial wet mass at the start of the hover segment. 

\begin{figure*}[t!]
\centering
\includegraphics[width=\textwidth]{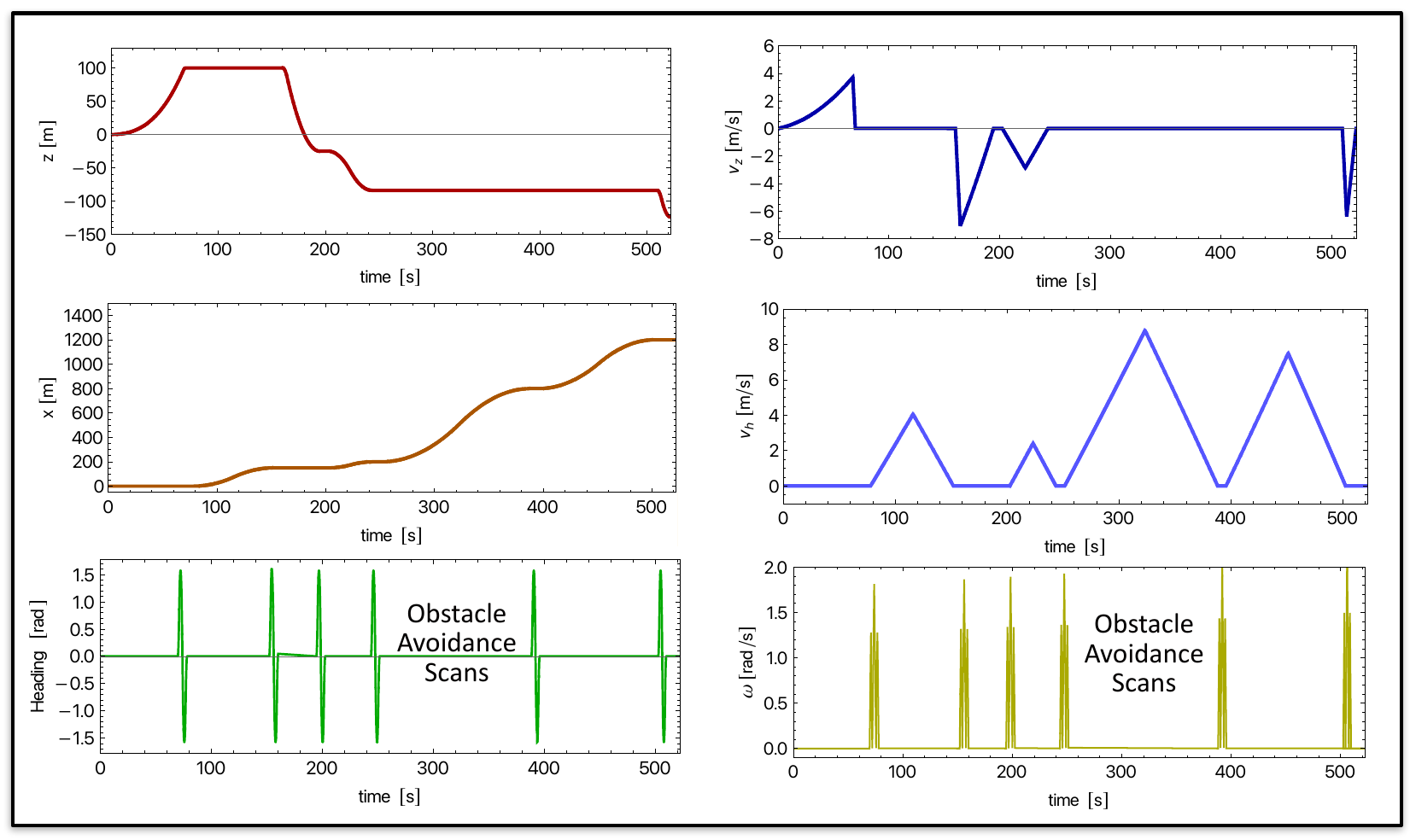} \,\,\,\,
\vspace{-0.3cm}
\caption{
\footnotesize{Two-dimensional trajectories of a 200kg vehicle traveling 600m into the MTP with geometry input from Model B of \cite{Carrer2024} and assuming long flat lava caves as implied by structural modeling  \cite{Blair_2017, theinat2020lunar}. 
330 N Vertical Thrust, 20 N Horizontal Thrusters, Specific Impulse 250 s, Ideal expansion.}}
\label{fig:ExTrajectory}
\end{figure*}

\renewcommand{\arraystretch}{1.2}
\begin{table*}[t]
    \centering
   \setlength{\aboverulesep}{0pt}
   \setlength{\belowrulesep}{0pt}
   \begin{tabular}{|c | c || c  | c | c | c | }
   \hline 
 Maneuver  &    Description  &    Propellant   &  Total Propellant   & $\Delta t$  &  Time Since  \\ 
 Segment    &                        &  $\Delta m$   &  Expended &   seconds &  Mission Start  \\  \hline \hline
Step 1 & 100 m Vertical Ascent & \cellcolor{yellow!35}9.074 kg & \cellcolor{yellow!35}9.074 kg & \cellcolor{yellow!35} 69.6 s & \cellcolor{yellow!35}69.6 s \\
   &  to Hover Over Lander & \cellcolor{green!25}9.074 kg & \cellcolor{green!25}9.074 kg& \cellcolor{green!25}69.6 s& \cellcolor{green!25}69.6 s\\ \hline
Step  2 & Scan  & \cellcolor{yellow!35}2.99 kg & \cellcolor{yellow!35}12.06 kg & \cellcolor{yellow!35}23.65 s & \cellcolor{yellow!35}93.3 s \\
  & to Locate Pit &\cellcolor{green!25}2.98 kg & \cellcolor{green!25}12.06 kg& \cellcolor{green!25}23.65 s& \cellcolor{green!25}93.3 s \\ \hline
Step  3 & Horizontal Surface &\cellcolor{yellow!35}11.60 kg & \cellcolor{yellow!35}23.66 kg & \cellcolor{yellow!35}73.3 s & \cellcolor{yellow!35}2.77 min \\
    & Traverse (150 m) & \cellcolor{green!25}9.60 kg & \cellcolor{green!25}21.66 kg & \cellcolor{green!25}73.6 s & \cellcolor{green!25}2.78 min \\ \hline
Step  4 & Scan & \cellcolor{yellow!35}2.65 kg& \cellcolor{yellow!35}26.31 kg & \cellcolor{yellow!35}22.73 s & \cellcolor{yellow!35}3.16 min\\ 
 & Above Pit  & \cellcolor{green!25}2.70 kg & \cellcolor{green!25}24.36 kg & \cellcolor{green!25}22.86 s & \cellcolor{green!25}3.16 min \\\hline
Step  5 & Vertical Descent & \cellcolor{yellow!35}5.58 kg &\cellcolor{yellow!35}31.89 kg  & \cellcolor{yellow!35}41.47 s & \cellcolor{yellow!35}3.85 min \\
    & Down Pit (225 m) & \cellcolor{green!25}5.75 kg & \cellcolor{green!25}30.11 kg & \cellcolor{green!25}42.70 s & \cellcolor{green!25}3.84 min \\ \hline
Step 6 & Scan to Plan & \cellcolor{yellow!35}2.47 kg & \cellcolor{yellow!35}34.36 kg & \cellcolor{yellow!35}22.19 s & \cellcolor{yellow!35}4.22 min \\
 & Angled Descent & \cellcolor{green!25}2.50 kg & \cellcolor{green!25}32.62 kg & \cellcolor{green!25}22.3 s &  \cellcolor{green!25}4.25 min  \\ \hline 
Step 7 & Angled Descent & \cellcolor{yellow!35}5.79 kg& \cellcolor{yellow!35}40.15 kg & \cellcolor{yellow!35}40.14 s & \cellcolor{yellow!35}4.89 min \\
    & Down Rock-Pile & \cellcolor{green!25}4.78 kg & \cellcolor{green!25}37.40 kg & \cellcolor{green!25}40.42 s & \cellcolor{green!25}4.92 min \\ \hline
Step 8 & Scan of Underground &  \cellcolor{yellow!35}2.28 kg & \cellcolor{yellow!35}42.44 kg & \cellcolor{yellow!35}21.64 s & \cellcolor{yellow!35}5.25 min \\ 
  & Tunnel &  \cellcolor{green!25}2.35 kg & \cellcolor{green!25}39.74 kg  & \cellcolor{green!25}21.83 s & \cellcolor{green!25}5.28 min  \\ \hline
Step 9 & Horizontal Underground& \cellcolor{yellow!35}49.8 kg & \cellcolor{yellow!35}92.26 kg & \cellcolor{yellow!35}131.4 s & \cellcolor{yellow!35}7.44 min \\
    & Traverse (600 m) & \cellcolor{green!25}14.71 kg & \cellcolor{green!25}54.45 kg & \cellcolor{green!25}133.7 s & \cellcolor{green!25}7.51 min \\ \hline
Step 10 & Scan Above & \cellcolor{yellow!35}1.27 kg & \cellcolor{yellow!35}93.53 kg  & \cellcolor{yellow!35}17.77 s & \cellcolor{yellow!35}7.73 min \\ 
  & Landing Site & \cellcolor{green!25}1.99 kg & \cellcolor{green!25}56.44 kg & \cellcolor{green!25}20.6 s & \cellcolor{green!25}7.73 min \\ \hline
Step 11 & 40 m Descent & \cellcolor{yellow!35}1.36 kg & \cellcolor{yellow!35}94.89 kg & \cellcolor{yellow!35}10.1 s & \cellcolor{yellow!35}7.90 min \\
& to Landing & \cellcolor{green!25}1.36 kg & \cellcolor{green!25}94.89 kg& \cellcolor{green!25}12.86 s & \cellcolor{green!25}8.07 min \\ \hline
    \end{tabular}
    \caption{Time and propellant expenditure broken down by mission segments shown in Figure \ref{fig:fig7} for a 200 kg wet mass vehicle conducting a 600 m MTP penetration mission ending in a landing. We fix the total vertical thrust to 330 N (sufficient to hover the 200 kg vehicle in lunar gravity) and the horizontal thrust to 20 N. 
    \textcolor{yellow!70!black}{Yellow Cells:}  vertical  $\Isp  = 250 s$ and horizontal $\Isp = 57 s$ corresponding to the scenario where horizontal thrusting accomplished with a mono-propellant, while vertical thrust and maneuvering accomplished with a $N_2$ cold-gas thruster. \textcolor{green!70!black}{Green Cells}: Both vertical and horizontal thrusting are accomplished with a 250 second $\Isp$ mono-propellant thruster. For mission segments involving horizontal thrusting, duration increases with increasing $\Isp$ as expected. Note that the slightly larger fuel consumption for scanning maneuvers involving higher horizontal $\Isp$ is due to the scan being performed with a heavier vehicle since fuel has been consumed overall by that point.}
    \label{tab:segbreakdown}
\end{table*}

\newpage
\vspace{0.08in}
\noindent 
\textbf{Vertical Ascent or Decent:} On/off thrust, constant over an interval of fixed $u_v$, with either accelerating upwards or breaking downwards will be the most fuel effective method of control: 
\bea
\frac{dm}{dt} = - \frac{|u_v | \, \Tv}{\vev} \quad \Rightarrow \quad m(t) = m_o -  \frac{|u_v | \, \Tv}{\vev} t\,.
\label{eq:mvert}
\eea
Vertical acceleration changes with time as fuel is depleted: $ a_z (t) = \frac{u_z \, \Tv}{m(t)} - g$, which we integrate to solve for the vertical velocity, $v_z (t)$ and position, $z (t)$: 
\bea
 v_{z} (t) &=& v_{z,0} - g(t-t_0) + u_z \vev  \ln \left( \frac{m(t_0)}{m(t)} \right)\,, \\
 z(t) &=& z_0 - v_{z,0} (t-t_0) - \frac{1}{2} g (t-t_0)^2  \\ \nonumber
&+& u_z\, \vev \left( 
(t-t_0)   - \frac{\vev}{\Tv} m(t) \ln \left(  \frac{m(t_0)}{m(t)} \right) \right)\,.
\label{eq:vert}
\eea
These expressions are used to solve for the duration and fuel cost via Eq.~\eqref{eq:mvert} of vertical ascent or decent. 

\vspace{0.08in}
\noindent \textbf{Horizontal Traverse while hovering:} 
Hovering is again achieved through PWM of the vertical thrusters while horizontal thrusters are throttled on and off. The mass flow rate is: 
\bea
\frac{dm}{dt} &=& - \frac{\Dv (t) \Tv}{\vev} - \frac{|u_h| \Th}{\veh} \\ \nonumber
 &\Rightarrow& \,\, 
m(t) = \left(m_0 + \frac{|u_h| \Tv \vev}{\veh} \right) e^{-\frac{g}{\vev} t}  -  \frac{|u_h| \Tv \vev}{\veh}\,,
\label{eq:mhovhor}
\eea
where $\Th$ to is the total thrust of $N_h$ horizontal thrusters.
As before, to maintain the hover, the duty cycle must be varied as $\Dv (t)  =  m(t) \, g/ \Tv$ where $m(t)$ now includes fuel depletion due to the horizontal motion. The one-dimensional horizontal acceleration, $a_x (t) = u_h T_h / m(t)$, is integrated to find horizontal velocity and position $v_x (t)$ and $x(t)$.  In all cases, LUX will start and end at rest, so that an obstacle avoidance scan can be performed before the next mission segment. Thus each horizontal traverse is broken up into an acceleration ($u_h = +1$), a rotation to align breaking thrusters, and a deceleration ($u_h = - 1$) segment to rest. These yield kinematic equations that can be readily solved for a fixed traverse distance. A (less fuel efficient) coasting phase may also be implemented if peak velocity must be limited.     

\vspace{0.08in}
\noindent \textbf{Obstacle Avoidance Scan Maneuvers}: will be performed at various stages in the mission to collect data which will be used by LUX to autonomously plan subsequent mission segments while constructing a detailed map. Scanning involves a 90 degree rotation about the vertical axes, followed by a 180 degree rotation, and another 90 degree rotation pointing LUX back in the original direction (all starting and ending at rest). 
This is achieved by throttling at least one x–y plane thruster at each of the three nodes (see Figure~\ref{fig:LittleLUX}), accelerating LUX about the z-axis to a maximum angular velocity, $\omega_{max}$ at half angle $\Delta \theta/2$. The opposing thrusters are then activated to decelerate LUX to rest.

Mass depletion due to hovering for the duration of the scan maneuver is again given by Eq.~\ref{eq:mhovhor}. As a simplified model, the angular rotation rate of a perfectly spherical LUX of radius $r$, $\alpha (t) = 6 r  u_h \Th / I_p (t)$, with moment of inertia $I_p (t) = \frac{2}{5} m(t) r^2$, can be integrated to compute the angular velocity and displacement $\omega = \omega_0 + \int_{t_0}^{t} \alpha (t) dt$ and $\Delta \theta  = \int_{t_0}^{t} \omega (t) dt$. 
For each rotation, LUX starts from rest and accelerates over the first half of the angular displacement, $\Delta \theta / 2$, reaching a maximum angular velocity, $\omega_{max}$. It then decelerates to rest over the remaining angular displacement, reaching zero angular velocity at $\Delta \theta$.  For each maneuver we solve for starting and ending time and mass.

\begin{figure*}[t]
\centerline{\includegraphics[width=\textwidth]{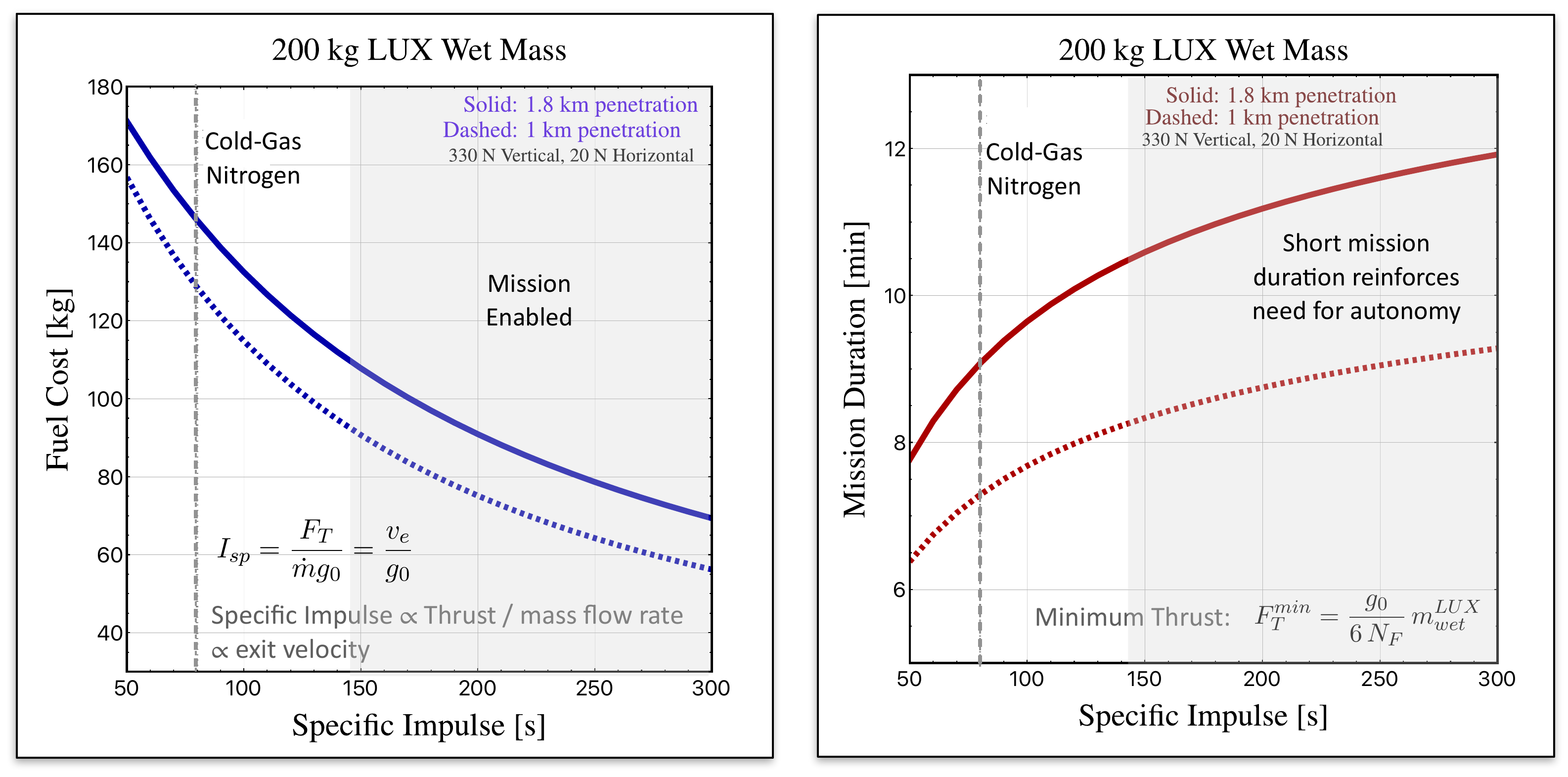}}
\caption{\footnotesize{Conservative estimate of the fuel cost and mission duration as a function of $I_{sp}$ of a 200 kg class wet mass vehicle  making kilometer-plus penetrations into the MTP as shown in Figure~\ref{fig:fig7}. Here we used 330 N vertical thrust, 20 N horizontal thrusters (327 N minimum required to hover 200 kg on the moon). As a sanity check, note that increasing the $I_{sp}$ while keeping total thrust fixed leads to less fuel consumption and also longer mission times. The latter can be understood as follows: an increasing $I_{sp}$ means mass drops ($\dot{m} = T/ (g_0 I_{sp})$) at a slower rate, and consequently acceleration stays closer to its initial value. While for lower $I_{sp}$ acceleration ramps up faster, ultimately decreasing mission time.}}
\label{fig:fig8}
\end{figure*}

\vspace{0.05in}
\noindent \textbf{Angled Traverse}: is the most complex (and risky) maneuver (for instance Step 7 in Figure~\ref{fig:fig7} involving the angled traverse down the breakdown mountain of the MTP).  The pit geometry in Figure~\ref{fig:fig7} reflects the best fit geometry ``Model B''  result from \cite{Carrer2024} which corresponds to a decent of roughly $L=77$ meters in length down a $\theta = 45$ degree slope. We start from rest at $(x_i, z_i) = (0,  L \sin \theta)$ and end rest at $(x_f, z_f) = ( L \cos \theta,  0)$ in order to perform scans. If LUX determines from its scan that a direct, unobstructed path to the tunnel entrance cannot be safely established, the traverse will be divided into multiple segments, with additional scans performed along the way (as discussed further below).

Although a low-fuel-consumption ballistic hopping trajectory may seem appealing, such a maneuver would almost certainly result in the vehicle colliding with the pit’s overhanging walls. Instead, LUX must perform a steady hover down the rock-pile, following the angle of the slope: $z = L \sin \theta - x \tan \theta$.
If the scan from the top of the rock pile cannot adequately assess the slope angle along the entire descent, LUX will need to stop partway down to perform an additional scan before proceeding.  Taking time derivatives: $v_z = -v_x \, \tan \theta $ and $a_z = - a_z \, \tan \theta$. Then, since $m(t) a_x = u_h T_h $ and $m(t) a_x =  \Tv (t) - m(t) g$, to follow the slope down, PWM will be utilized to maintain:  
\bea
\Tv (t) &=& m(t) g - \tan \theta \, \Th (t) \, ,
\eea
where $\Th (t) = u_h \Th$ and $\Tv (t) = D_v(t) \Tv$.  This motion consists of two segments - an acceleration in horizontal thrusters $u_h = +1$ to maximal velocity followed by a deceleration $u_h = -1$ to rest, and the mass flow rate is: 
\bea
\frac{dm}{dt} &=& - \frac{|u_h | \, \Th}{\veh} - \frac{D_v (t) \Tv}{\vev} \\ \nonumber
&=&- \frac{|u_h | \, \Th}{\veh} - \frac{ \left( m(t) g -  u_h \Th \tan \theta  \right)}{\vev} \,,
\eea
which leads to fuel depletion governed by:
\bea
m(t) &=& m_0 e^{-\frac{g}{\vev}t} \\ \nonumber
&&\quad \,\, + \,\, \frac{\Tv}{g} \left(u_h \tan \theta - |u_h| \frac{\vev}{\veh} \right) \left(1 - e^{-\frac{g}{\vev}t} \right)
\eea
Integrating $a_x(t) = u_h \Th / m(t)$ and $a_z (t) =  - a_x(t) \tan \theta$ yields expressions for $v_x(t)$ and $v_z (t)$.

\subsubsection{Full Mission Simulation}
As discussed above, Figure~\ref{fig:fig7} illustrates the sequence of expected propulsive maneuvers the vehicle will execute while exploring the MTP (for pit geometry from the model of  \cite{Carrer2024}): LUX will deploy from a CLPS lander. It will ascend vertically to a fixed altitude that will be dependent on the lander range from the MTP. It will hover in place and perform a long-range lidar scan to positively locate the pit entrance. It will then translate to the pit, scan again, and descend to a safe hovering standoff distance above the breakdown mountain. It will then scan and move in a to-be-determined number of increments (Step 7) before it successfully enters the intact cave tunnel. 

Certain unknown geometric inputs are required. For instance the descent distance into the pit, the inclination and size of the breakdown mountain, and the anticipated size of the tunnel beyond. These values are also incorporated into the simulator; however, for benchmarking purposes, we estimate them based on remote sensing data, as illustrated in Figure~\ref{fig:fig7}. For instance, structural modeling analyses \cite{Blair_2017} indicate the potential for enormous passages due to the low lunar gravity and lack of atmospheric erosion: up to a kilometer wide, hundreds of meters in height and many kilometers long. This suggests that once the vehicle successfully navigates the hazardous rock pile and enters the overhead cave, it will likely have an unobstructed path for horizontal traversal, limited primarily by the lidars's maximum range.

Figure~\ref{fig:ExTrajectory} gives an example 2D Mission Simulator trajectory for the maneuvers shown in Figure~\ref{fig:fig7} ending in a 600 m MTP penetration. Table~\ref{tab:segbreakdown} shows the breakdown of fuel cost and duration for two different scenarios corresponding mono-propellant (blue,shaded) and mono-propellant for vertical thrust and cold-gas nitrogen for horizontal thrust (red, shaded). From this we see that a sizable fuel penalty is being paid for using cold-gas horizontal thrusters.

\begin{figure*}[t!]
\centering
\setlength{\tabcolsep}{10pt}
\renewcommand{\arraystretch}{1}
\begin{tabular}{c}
\begin{tabular}{cc}
    \includegraphics[width=.45\textwidth]{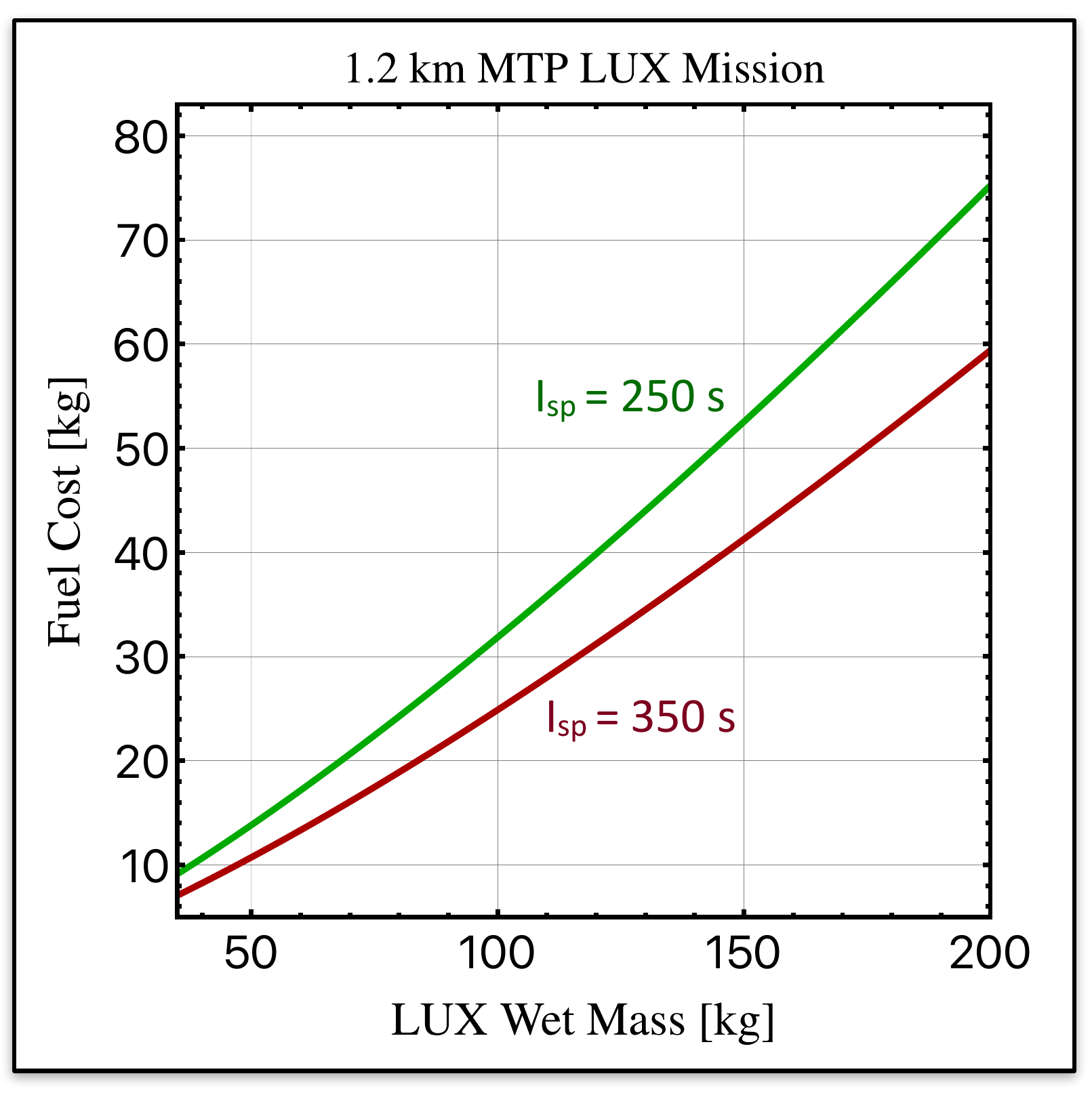} \hspace{0.05in}
&
    \includegraphics[width=.45\textwidth]{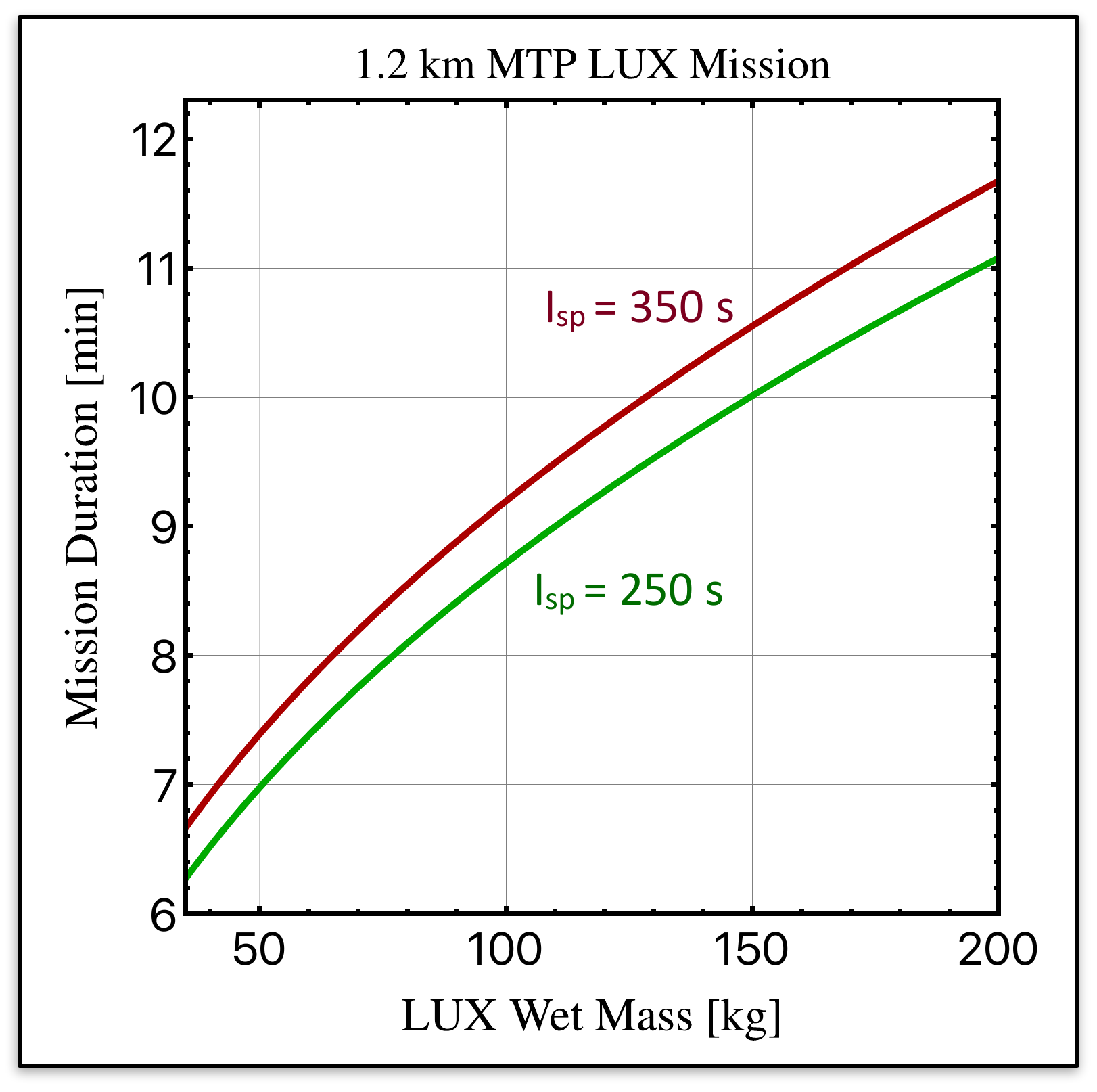}\\ \vspace{0.05in}
\end{tabular} \\ 
\begin{tabular}{cc}
    \includegraphics[width=.45\textwidth]{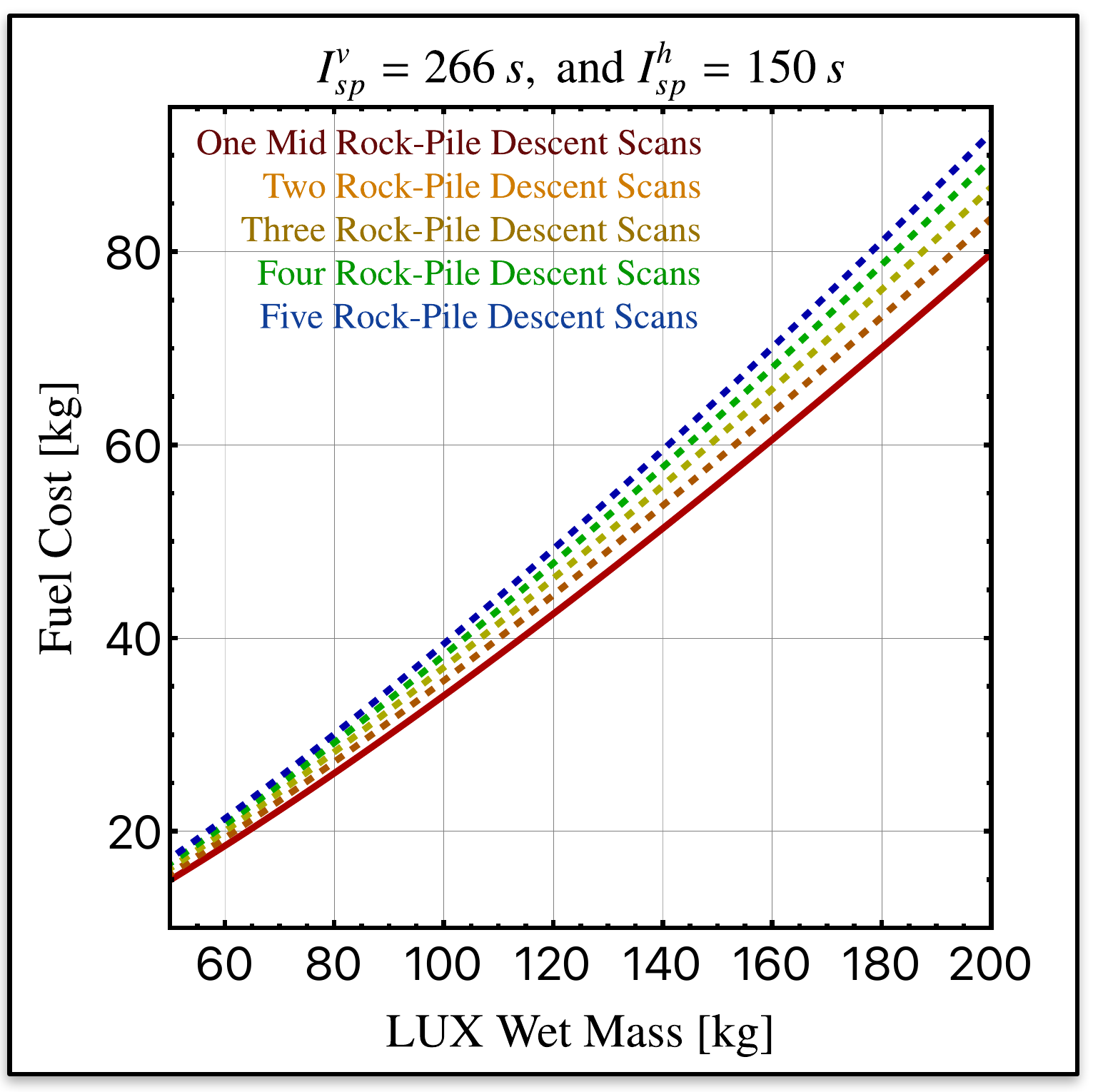}  \hspace{0.05in}
&
    \includegraphics[width=.45\textwidth]{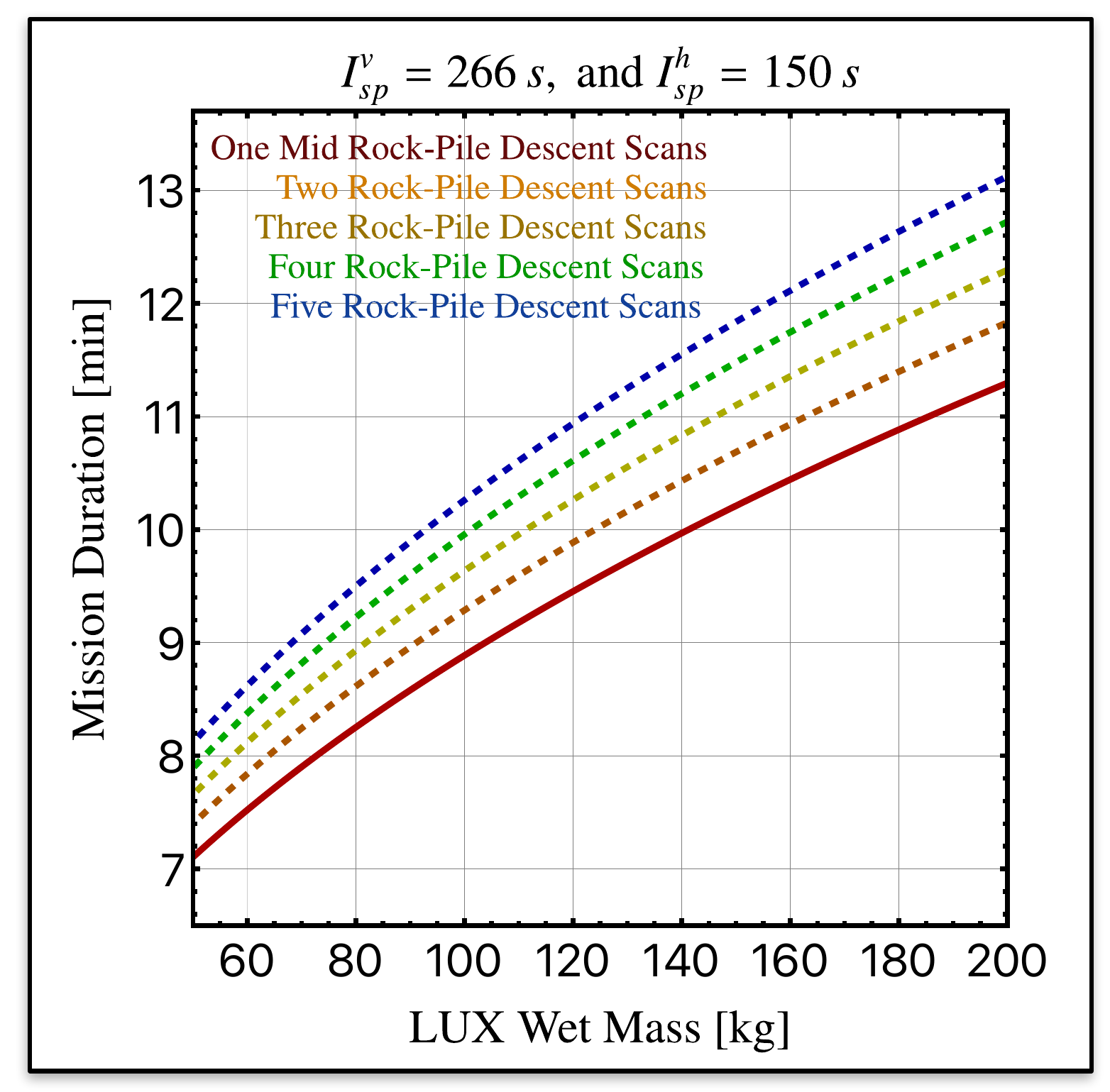} \\ 
\end{tabular}\\ 
\end{tabular}
\caption{\footnotesize{
Thrust for horizontal motion $\&$ maneuvering is fixed to 18 N, while vertical thrust is fixed to the minimum needed to hover the remaining wet mass on the moon. \emph{Top}: The mission simulator results recast in terms of LUX vehicle wet mass - these show that the mission closes for a vehicle mass which can be landed on the Moon as a CLPS payload. \emph{Bottom:} The mission still closes if additional obstacle avoidance scans are required during Step 7 (the rock-pile descent), the most risky segment the mission.
}} 
\label{fig:Fig10}
\end{figure*}
%

\subsection{Results: Minimum Thruster Specific Impulse}
\label{subsec:MinThrust}
Figure~\ref{fig:fig8} above shows the estimated fuel cost and mission duration (including each segment of Figure~\ref{fig:fig7}) for 200 kg wet mass vehicle conducting kilometer-plus penetrations beyond the MTP as a function of $\Isp$. These simulations show that  multi-kilometer penetrations into a lunar cave are possible. The requirement on mission closure can be expressed in terms of the minimum thruster specific impulse: 
\bea
\boxed{
I_{sp} \gtrsim 150\, \text{s for $>$ 1 kilometer penetration mission.}
}\nonumber
\eea
A simple inert nitrogen gas thruster has a maximum theoretical $I_{sp}$ of about 70 s (existing COTS thrusters e.g., like those offered by Moog,  have an $I_{sp}$ of around 55 s). The plot on the left of Figure~\ref{fig:fig8} indicates that the fuel requirements would make the mission infeasible with a cold gas nitrogen thruster.  

Note that in Figure~\ref{fig:fig8} increasing the $\Isp$ while keeping total thrust fixed leads to less fuel consumption and longer mission times. The latter can be understood as follows: an increasing $\Isp$ means fuel is depleted at a slower rate, $\dotm = T/ (g_0 \Isp)$, and consequently acceleration stays closer to its initial value. While for lower $\Isp$ acceleration ramps up faster, ultimately decreasing mission time. 

While the fiber data link allows LUX to be operated under supervised autonomy or even ``pilot override'' control, the short mission duration quantified in Figure~\ref{fig:fig8} highlights the importance of full autonomy capability. 

\subsubsection{LUX Payload Mass Budget}
\label{subsec:payload}
The LUX mission closes for a vehicle mass which can be landed on the Moon as a CLPS payload (50-200 kg). The plots in the top panels of Figure \ref{fig:Fig10} show the variation in fuel requirement and duration for a 1.2 km penetration mission as a function of LUX vehicle wet mass, with the $\Isp$ of both vertical and horizontal thrusters fixed to 250 seconds and 350 seconds. These simulation results indicate that, given a mission enabling $\Isp$ for horizontal and vertical thrusting (roll, pitch and yaw can be accomplished with cold-gas), candidate LUX vehicle wet mass must be greater than about 50 kg in order to both enable the mission and still accommodate a reasonable science instrument payload (as will be discussed further below). 

In Figures \ref{fig:fig8} and \ref{fig:Fig10} the vertical thrust is fixed to be the minimum required to hover a vehicle of a given wet mass on the moon. 
At this stage, we have not identified a hard constraint on the required horizontal thrust. Increasing horizontal thrust results in higher peak horizontal velocities, shorter mission durations, and reduced fuel consumption for a fixed penetration distance. However, shorter mission durations impose more demanding requirements on onboard autonomy and RCS response times. Furthermore, peak horizontal velocities (e.g., 4-8 m/s, see Figure~\ref{fig:ExTrajectory}) may ultimately be constrained by the capabilities of the autonomy system and the operational tolerances of the payload instruments.

\begin{figure*}[t]
\centerline{\includegraphics[width=\textwidth]{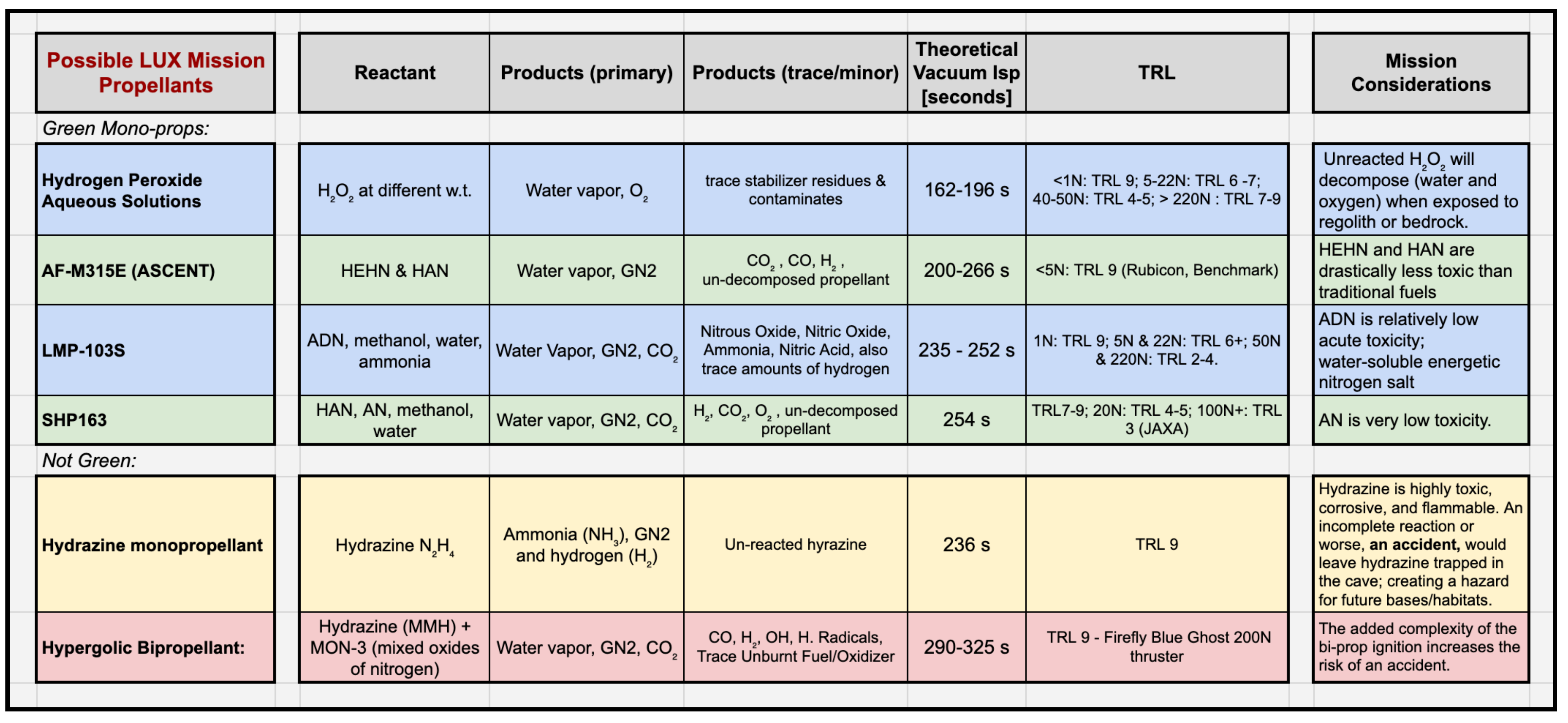}}
\caption{Potential MTP mission-enabling propellants for use by LUX. In general, the higher the $I_{sp}$, the longer and more ambitious the mission can be. Not only are currently existing green mono-propellants at low TRL, but they correspond to lower thrust levels than would be needed to hover a 50-200 kg class LUX vehicle in lunar gravity. For a review on recent  ``green'' mono-propellant see \cite{aerospace8010020}. Traditional hypergolic examples also listed for comparison. Also listed is a note on mission considerations for each fuel; for more detail see the discussion in Section \ref{subsec:ScienceCONOPS}.}
\label{fig:fig10}
\end{figure*}

\subsubsection{Multiple Obstacle Avoidance Scans}
\label{subsec:scans}
The example trajectory in Figure~\ref{fig:ExTrajectory} and Table~\ref{tab:segbreakdown}, as well as the simulations reported in Figure \ref{fig:fig8} and the top panel of Figure \ref{fig:Fig10}, were computed assuming LUX can traverse down the rock-pile in one straight shot (Step 7 of Figure~\ref{fig:fig7}). In reality, the angled-descent is likely the most complex (and risky) segment of the mission and additional obstacle avoidance scans may be required. 

For terrestrial underwater cave exploration with hovering AUVs (now conducted routinely), the vehicle can navigate complex obstacles by increasing the frequency of the spherical scans. However, unlike neutrally buoyant AUVs, scans for LUX come at a fuel cost. Scanning maneuvers necessitates using horizontal thrust to decelerate LUX to a full hovering stop, scanning and then accelerating again (all while pulse-width-modulating the horizontal thrusters to ensure a constant safe angle of decent is maintained). The plots on the bottom panel of Figure \ref{fig:Fig10} show that the mission still closes despite the increase in required fuel (about 1-2 kg per scan) when multiple obstacle avoidance scans are conducted during Step 7.

While the overhead cave is expected to be largely free of lunar dust, the pit and breakdown slope are anticipated to contain (positively charged \cite{miyake2026plasma}) dust particulates. Another important distinction between LUX and AUVs, which highlights the possible complexities of Step 7, is that the vehicle exhaust plume will interact with this dust, stirring it up\footnote{plume-dust interaction in a closed environment like a lunar pit is beyond the scope of the current paper but is being worked on at Stone Aerospace}. LUX will also be equipped with a mm-wave narrow field radar to assist with obstacle avoidance and path planning under degraded sensor conditions. A candidate COTS lidar unit is the VUX-1LR unit offered by Riegl with a software variable 600 to 1,800 m range. This is a time-of-flight unit that returns up to 15 range bins per pixel. The mm-wave radar discrete units will mainly be used for real-time validation of the maximum range bins, which will represent hard target rock surfaces and not suspended dust.  

There is a heritage in this approach - the ``sea urchin'' discrete radar array architecture traces directly to early sub-surface AUV designs (e.g., for the DEPTHX vehicle \cite{StoneChap10}). However, the degree of reduction of full obstacle-avoidance scans remains a topic of ongoing work. A key component of early LUX mission design will be to establish the minimum safe obstacle-avoidance standoff distance under conditions where plume-activated lunar dust may interfere with or spoof lidar measurements, as well as to determine the density and placement of dust-penetrating mm-wave radar units required to augment lidar and maintain safe forward motion. Current AUV autonomous architectures will be enhanced by integrating edge-computing and AI models trained on data from terrestrial caves, including scaled environments, supplemented by computer-generated simulation datasets. Ultimately, this will quantify the extent to which reliable and safe path planning can be achieved despite incomplete training data and imperfect environmental knowledge. Candidate instruments, their rational, and further considerations are presented in detail in Section \ref{sec:InstrumentPayload} below.

\subsection{Propellant Trade study}
\label{subsec:propTradeStudy}
The LUX mission is by default feasible using standard high $\Isp$ hypergolic fuels like MMH / MON-3. 
However, as discussed above, the LUX mission must avoid utilizing bi-propellants or even well established mono-propellants like hydrazine (which will be used by the MoonFall hoppers). Unburned hydrazine, and nitrous oxides are highly carcinogenic, and no hypergolic bipropellant can guarantee close to 100$\%$ combustion. An even greater concern would be an inadvertent crash of the vehicle and a rupture of the fuel tank or lines, leading to a major propellant spill. This would not be an issue on the surface, where GCR radiolysis and temperature fluctuations will break down the un-reacted fuel. But underground the material could persist indefinitely and be a persistent hazard at a future human base. 

Exploration must minimize contamination and preserve the science that LUX is meant to enable. For this reason it would be prudent to design LUX so that thrust and maneuvering are accomplished with a (lower $\Isp$) simple inert cold gas thruster or a ``green'' mono-propellant \cite{aerospace8010020} that can approach almost 100$\%$ decomposition.  

The ideal propellant would be nitrogen gas; however, as discussed above, its $\Isp$ is simply too low to enable the mission. A cold-gas helium thruster might appear to be a viable alternative: the lower molecular weight of helium yields a theoretical maximum vacuum specific impulse of approximately 150–180 seconds. However, helium’s low density necessitates substantially larger and heavier propellant tanks. Additionally, storing helium in such large quantities presents challenges due to its propensity for leakage. 

A novel approach under investigation \cite{NIAC} involves utilizing PoF-delivered optical power to enhance the $I_{sp}$ of a cold gas thruster. This enables longer missions with less onboard fuel. Optical laser energy from the vehicle deployed fiber is fed into the propellant stream increasing the gas temperature by $\Delta T$ as it generates thrust. Assuming non-isentropic heating (e.g., via a solid heat exchanger) of an incompressible propellant, followed by rapid approximately isentropic expansion through the nozzle, conservation of energy yields:
\begin{align}
I_{sp} = \frac{1}{g_0}\sqrt{\frac{2\gamma}{\gamma - 1} \frac{R}{W} \, \left( T_0+\Delta T\right) \eta_n } + \frac{P_e A_e}{\dot{m} g_0}\,,
\label{eq:heatedIsp}
\end{align}
where $\eta_n \sim 85$-$95\% $ is the nozzle efficiency; $R = 8.314$ J/mol-K. For nitrogen gas: $C_p = 1029$ J/kg-K, $\gamma= 1.4$, and $W =28$ g/mol. $T_0$ is the original stagnation temperature.  Therefore, $I_{sp}$ increases as the square root of propellant temperature, while thrust remains unchanged\footnote{This approach shares similar physics to the Heat Exchanger Thruster \cite{Kare1,Kare2}, but critically utilizes non-line-of-sight PoF instead of power beaming.}. Because $\Isp$ scales with the square root of temperature, achieving a mission-enabling performance improvement for a  PoF-enhanced nitrogen gas thruster would require a laser system of impractical size and power for a CLPS lander mission.  

The Table in Figure~\ref{fig:fig10} summarizes green monopropellants \cite{aerospace8010020} with mission enabling $\Isp$'s (enabling LUX to achieve greater than 1 kilometer exploration into the sub-surface lava tube), along with respective reaction products and their impact on science and exploration objectives (see discussion in Section \ref{subsec:ScienceCONOPS} for constraints placed on propellant products by specific science objectives). Based on this, our recommendation is to adopt ASCENT monopropellant as the preferred option, with hydrogen peroxide retained as a backup alternative. However, as can be seen by the current TRL and thrust levels listed in Figure~\ref{fig:fig10}, it is clear that scaling existing green thrusters to enable lunar hovering and maneuvering of a 50-200 kg LUX vehicle is a technical development required to enable the LUX mission. 

Monopropellant thrusters use a single propellant that undergoes an exothermic decomposition as it passes through a catalyst bed, which typically requires preheating to a minimum activation temperature before the reaction can initiate and become self-sustaining. PoF optical power can be used to supply this pre-heat power to the catalyst bed of large (100 N class) Green mono-propellant thrusters. This will enable on-demand thrusting, improved thrust control and average higher $I_{sp}$.

As shown in Table \ref{tab:segbreakdown}, a high specific impulse (greater than 150 s) would also be ideally utilized for horizontal thrusting. This is an operational regime in which PoF preheating may be particularly important. Unlike repeated takeoffs and landings, for which sufficient time is available for thruster startup and preheating, horizontal thrusting may require rapid response times and, consequently, higher power levels delivered to the catalyst bed. Two key technical questions remain: how long can existing thrusters remain inactive before additional preheating or a full startup sequence is required, and to what extent do valve-opening and valve-closing transients reduce the average effective specific impulse ($\Isp$), particularly during short-duration firings? These questions are being investigated as part of the ongoing NIAC study to assess the feasibility and potential benefits of PoF preheating for the LUX mission.

\begin{figure*}[t]
\centerline{\includegraphics[width=\textwidth]{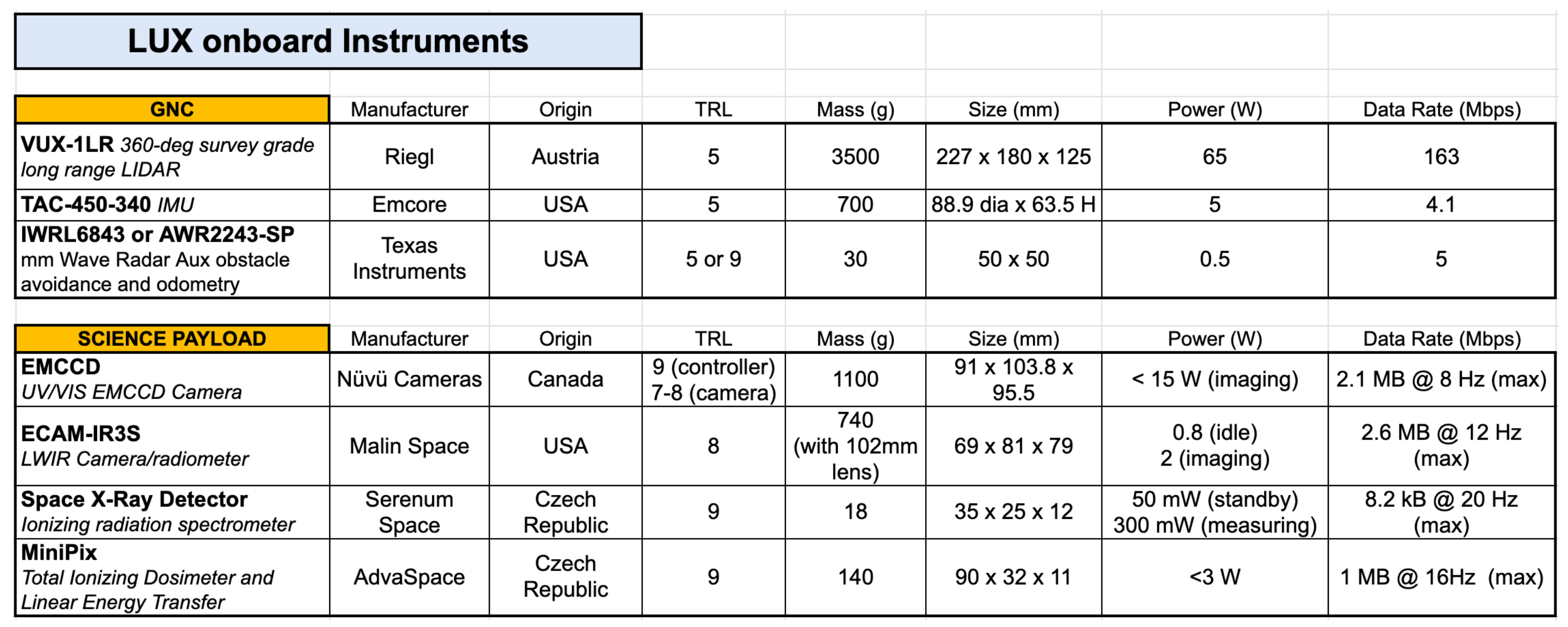}}
\caption{Preliminary recommendations for a pragmatic navigation, mapping, and science instrument payload for the initial LUX mission.}
\label{fig:fig11}
\end{figure*}

\section{Science and Instruments Payload Definition}
\label{sec:InstrumentPayload}
The LUX mission – that of leaving a lunar lander, identifying and targeting the skylight entrance of a partially collapsed lava tube, and then entering and exploring far, far into it – will rank as one of the boldest robotic missions yet undertaken. Because of the short duration of the mission (under 15-20 minutes due to fuel limitations) and the complex, unexplored 3D overhead environment, operation of the vehicle must be fully autonomous. Autonomy operates on sensed data from the environment, acquired and acted upon in real time, and driven by high level goals. This requires instrumentation for guidance, navigation, control, mapping, 
and obstacle avoidance that go beyond classical dead reckoning and 2D obstacle avoidance systems (as are currently employed by lunar landers). A common method for achieving this on Earth (and, as well, on the moon and Mars) is via stereo vision. This will not be possible on the LUX mission because caves have no ambient light. Likewise, GNSS and star tracking will not be available to LUX. 

Below we summarize a preliminary viable instrument suite to enable exploration and situational awareness for LUX that is based on decades of successful field experience at Stone Aerospace operating autonomous vehicles in unexplored, overhead environments. The LUX science payload has its own unique limitations. The vehicle will be operating in total darkness once it enters the cave; payload mass will be extremely limited (due to the large percentage of vehicle mass required for hovering propellant and related subsystems). This rules out the ability to carry certain traditional heavy general purpose planetary instruments (e.g. GCMS). Furthermore, the anticipated extraordinary dimensions of the tunnel (potentially in excess of a kilometer wide by hundreds of meters in height) and the requirement for obstacle avoidance that will generally place the vehicle flight trajectory in the center of the tunnel, means that there will be extreme difficulty with operating traditional optical standoff instruments (e.g. Raman spectrometers). There are, however, a number of very practical measurements that can be made and which are essential to an assessment of possible future human use of lava tubes as an element of lunar base architecture. We present our first cut recommendations for a pragmatic payload for the initial LUX missions in Figure \ref{fig:fig11}.

\subsection{GNC, Mapping, Obstacle Avoidance}
\label{subsec:navInstraments}
The upper half of the Table in Figure~\ref{fig:fig11} contains a summary of possible navigation instruments (these off-shelf instruments will still need to be space qualified). We now summarize the rational.  

\subsubsection{Core Guidance}
We envision a multi-stage guidance system for LUX. An initial seed position and attitude (yaw, pitch, roll) vector can be directly read from an inertial measurement unit (IMU). These range, both in size and accuracy, from MEMS chip-level devices, to fiber optic gyros (FOG), to ring laser gyros with high grade accelerometers (the last being the gold standard). The FOG solution is a median between the two which, in particular, maintains very stable pointing accuracy in a relatively compact, low mass housing. As a starting point for the design, we have selected the Emcore TAC-450-340 FOG IMU class instrument. This is not inherently radiation-hard, but with sufficient additional qualification and methodology now becoming standard practice in the CLPS lander program, the instrument can be shielded and turned off during transit from Earth to the lunar surface to minimize single rare event  risk (e.g., due to a solar flare). Similarly, once LUX is inside the cave, radiation risk becomes minimal due to shielding from the overhead rock. This limits operational radiation exposure to low-risk GCR exposure during the brief transit from the lander to the cave.

Pure IMU-based navigation has inherent random walk drift that can be significant, particularly at high attitude rates that would be experienced, e.g., in the pre-exploration yaw-scan maneuvers planned. Position estimates for the vehicle state vector can be significantly improved by using doppler radar, which can output a real time 3D velocity vector. Position can thus be obtained by single integration (as opposed to a double integration from IMU data). An initial search for a suitable velocity sensor identified the TI IWR6843 (and its rad-hard equivalent AWR1843) mm-wave radar units. These are board-level, compact units (with typical dimensions of 50 x 50 mm). They contain an onboard digital signal processor (DSP) (or ARM Cortex) core that provides the local computing architecture required to execute trajectory tracking algorithms. For LUX, we envision a nadir-pointing IWR6843 for providing both absolute standoff tracking height of LUX while flying and a 3D velocity vector, both of which will be fed to a common Kalman filter to estimate the LUX real time state vector. These combined datasets provide the seed for exploration path planning to be improved upon by auxiliary sensors described in the next subsection.

\subsubsection{Exploration Mapping, Obstacle Avoidance, SLAM}
As mentioned above, all dead-reckoning navigation solutions eventually drift unless there is an external means of making corrections. The standard solution on Earth in 2026 is GNSS. Unfortunately, there is no GNSS, or any other RF-based navigation aid, inside a lunar lava tube. One way around this is to use feature-based navigation aiding. Firefly Aerospace, in its successful Blue Ghost-1 CLPS lander mission, used 2D machine vision to compare the vehicle’s position as it descended to the lunar surface against orbital imagery previously acquired by the LRO satellite. This only works if there is pre-existing information to compare against, and it remains an option for LUX to aid navigation from the lander to the MTP skylight. Once LUX enters the skylight pit this option ceases to exist. The way on is to acquire 3D point cloud data (e.g. using lidar) that is sufficiently dense to capture the morphology of the environment –  both the unexplored cave ahead  and the recently explored cave behind the vehicle. By pattern matching the acquired geometry from each new scan cycle with previously seen features, an independent means of correcting the navigation estimate can be achieved. As an added benefit, lidar requires no ambient light and performs optimally in darkness.

There are many strategies for acquiring and using point cloud data for mapping of previously unexplored subterranean voids. One of the most effective field-proven approaches is that used by the commercial SUNFISH AUV \footnote{ https://sunfishinc.com/}, which acquires periodic 4-$\pi$ steradian high density scans about the vehicle and then processes those for forward path planning (or for emergency egress) \cite{richmond2025largescale,richmond2020autonomous,richmond2023field,richmond2025largescale}. While this approach is highly effective for a neutrally-buoyant AUV, for LUX each scan while hovering costs precious propellant and shortens the maximum exploration radius. Thus, there is a penalty (e.g., as show in in Figure \ref{fig:Fig10}) for using any more than the minimum spherical scans needed to complete the mission. This leaves the challenge of creating detailed maps of the tunnel between successive spherical scans as exploration progresses deeper into the cave.
Additionally, for lunar caves there is the unique problem of anticipated scale. The likely enormous size of the main tunnel (potentially reaching a kilometer wide and hundreds of meters in height) may dramatically contrast with potentially irregular constrictions in the transition zone between the base of the skylight pit and the main tunnel. An instrument capable of varying range is needed. Finally, to maximize the exploration range within the main tunnel, we aim for LUX to maintain a ground-track speed of approximately 5–10 m/s or higher. Capturing detailed morphological data (essential for assessing the tunnel’s structural integrity) would therefore require an instrument capable of acquiring measurements at extremely high rates. While several terrestrial instruments meet the above described mission criteria, these requirements exceed the capabilities of current space-rated systems, making the space qualification of suitable terrestrial instruments a major driver of the mission development timelines.

An analysis of current survey-grade lidar systems (mainly for drone-based aerial topography) identified one unit of particular interest: the Riegl VUX-1LR-22. There are some key performance metrics associated with this instrument that make it an ideal match for the LUX mission: \emph{i.} A software-selectable scan speed, variable from 10 to 200 revolutions (scan cycles) per second; \emph{ii.} A pulse repetition rate of up to 1.5 MHz (that is, acquisition of 1.5 million 3D point measurements per second); \emph{iii.} A software-selectable range out to 1,845 m; \emph{iv.} Storage of up to 15 time domain returns (target echoes) per pulse (i.e. for each measured 3D point); and \emph{v.} Planar scanning, 360-degrees per scan. With these capabilities, for LUX moving at a speed of 5 m/s in a  1 kilometer wide by 100 m high tunnel, the surface topography would be captured at a longitudinal spacing (along the flight path) of 25 mm and a radial spacing (along the tunnel cross section perimeter) of 1.5 mm. The software-selectable range resolves the transition problem.

The intended mounting of the lidar device on LUX is shown in Figure \ref{fig:LittleLUX} and Figure \ref{fig:LUXschematic} below. The VUX-1LR-22 projects a scan plane perpendicular to the forward motion vector of the vehicle. Because of this it must be forward mounted such that the scan plane does not intersect any other vehicle component (for the current design this is defined by the two forward landing pads). As defined in Figure \ref{fig:fig7}, the vehicle must  periodically stop, while hovering, and acquire a full 4-$\pi$ steradian spherical scan. Given that the VUX-1L4-22 projects a 360 degree scan plane this can be accomplished by a pure yaw maneuver in which the vehicle yaws -90 degrees, yaws +180 degrees, and then yaws -90 degrees before proceeding with the next longitudinal move. Calculations from the simulator in Section \ref{sec:MissionClosure} indicate that the cost of such a maneuver will be 12-20 s of hover time plus  approximately 1-2 kg of fuel cumulatively for all thrusters per scan maneuver (depending on the wet mass of the vehicle).

From a systems and communications standpoint, the VUX-1LR-22 will dominate the design. It will be the heaviest sensor (3.5 kg) and most power hungry (65 W) of all the onboard devices. Furthermore, it generates in excess of 435 Mbps data rate, which will consume a large portion of the fiber data uplink bandwidth. This high data rate is certain to ``swamp'' the uplink-to-Earth capabilities of the CLPS lander and DSN, so arrangements will need to be made for a large, redundant, high speed solid-state drive setup on the lander to receive the data in real time, and then uplink to Earth as DSN receiver time is available.

\subsubsection{Mitigating the Impact of Lunar Dust}
As a final consideration, we now address the issue of the thruster plume interaction with lunar regolith raised in Section \ref{subsec:scans}. 
For the lunar surface, a wide range of studies (both experimental and simulation) has been devoted to this topic (e.g. see \cite{jimenezcuesta2025plume,Gao2024NumericalSO,bajpai2024plume}).
Furthermore, video imaging from the Firefly Blue Ghost-1 mission showed significant dust motion during landing. Lateral particle velocities can exceed 1 km/s and the Blue Ghost imagery suggested that vertical rebound of plume activated dust particles was sufficient to interact as a buoyant force on the lander. 

For the LUX mission CONOPS we expect to be transiting high enough above the lunar surface from the lander to the MTP skylight to not experience any effects from plume-regolith interaction. 
However, dust is expected to cover the breakdown mound at the entrance pit’s base, potentially extending hundreds of meters into the basal tunnel, according to the position currently held by planetary scientists. Although no data exist for the deep interior of the lava tube, it is generally expected to feature a pristine basaltic surface with minimal to no debris. We must assume that during the transition maneuver (Step 7 in Figure \ref{fig:fig7}) dust may be stirred up in the vacuum about the vehicle. Normally, this could be a problem for lidar measurements, since most devices record the first return in a time-of-flight range measurement. Fortunately, the VUX-1LR-22 captures up to 15 time-domain bins per 3D point, enabling last-return extraction and range-gating to reject alias returns and recover true tunnel geometry.
Such scenarios can be simulated in a thermal vacuum chamber, and conducting these tests will be essential to ensure that LUX measurements are not compromised or falsely triggered by the random presence of regolith dust.

As a safety measure, since the lidar data forms a crucial input not only into SLAM feature navigation aiding, but also for obstacle avoidance, we will plan to equip LUX with an array of IWR6843 mm-wave radar units to provide redundant obstacle avoidance stand off ranges. Unlike lidar, millimeter-wave radar is highly resilient to dust storms. Because millimeter waves (typically operating between 24 GHz and 80 GHz, with wavelengths of 3.75 mm to 12.5 mm) are much larger than typical regolith dust grains (usually 0.01 to 20 microns), the signal passes through the dust cloud relatively unobstructed. The number of these auxiliary radar units, and their placement and pointing angles on LUX will be a part of the final vehicle design. The utility of an  ''urchin-like'' array of highly directional sensors for obstacle avoidance was definitively demonstrated in the past AUV field deployments \cite{StoneChap10}. Simulations will be needed to define the optimal solid angle spacing of the mm-wave radars and the potential need for anti-alias asynchronous firing, but this approach, and the time-domain last-return processing of lidar data, seems a viable means of resolving any potential dust-plume issues during the mission.

\begin{table*}[t]
    \centering
    \label{tab:scores}
    \begin{tabular}{|c ||c| c| c| c| c | c | c | c | c | c | c | }
        \hline
        Camera & Zoom & Vendor & Length  &  $f/\#$ & FOV & FOV &DOF & DOF & DOF & Resolution  \\ 
       System   &  & (mm) & (mm) &  & Angular  & $W \times H  @ 100\,m$   & Distance & Near &  Far& (mm)\\ 
        \hline
        \hline
      Context Camera   & Fixed & Custom & 13.3 & 2.8 & 70.5°  & 100m$\times$100m& 25  & 5.0 & $\inf$ &  195 \\ \hline
     Stereo    & in  & Custom& 260.0 & 5 & 4.1° &5.12m$\times$5.12m & 100 & 93 m & 108 m & 10 \\
       Camera  & out & Custom & 86.7 & 3.2 & 12.4°  &15.36m$\times$15.36m & 100 m  &  70 m  & 172 m & 30\\ \hline
Radiometer    & Fixed & Malin Space & 19.0 & 1.6 & 39.8°  &  57.35m$\times$44.34m & 14 m & 6.85 m & $\inf$ & 179  \\ \hline
    \end{tabular}
     \caption{Summary of identified camera and lens performances to meet LUX mission requirements (imaging a very large dark void). Resolution is for a target at 100 m.}
     \label{Table:optical}
\end{table*}

\subsection{Science Payload}
\label{sec:sciencepayload}
The initial LUX mission instrument selection prioritizes assessing lunar lava tubes as potential astronaut habitats and infrastructure sites. Their relatively stable temperatures, shielding from  radiation, and protection from impacts make them  more hospitable than the lunar surface. Measuring and validating these environmental conditions is therefore a primary LUX mission objective. A compact summary of the LUX recommended science instrument payload is given in the lower half of the Table in Figure~\ref{fig:fig11}, these include the following capabilities: 
\begin{itemize}
\item \emph{Context Camera} to capture footage at wide-angle during the \emph{in-flight} mission segment as LUX navigates through the cave. The camera will provide context for lidar data and a ``cinematic'' record of exploration.
\item \emph{Stereo cameras} to image cave walls in detailed 3D during the \emph{in cave stationary/landed} mission segment. This will identify compositional variations, capture textures, and identify cracks and other structural features with a resolution of 1 cm. Additionally, these cameras could also be used to study regolith settling time if LUX lands close enough to the cave entrance to allow for such studies.
\item \emph{Long-wave IR radiometer} that can measure the temperature of the cave walls.
\item \emph{Radiation detectors/dosimeters} to characterize the radiation environment  outside and within the lava tube.
\end{itemize}
Understanding the size, texture, and physical state of a lava tube could determine, for instance, if there are cracks or other signs of instability (e.g., indicating future rock fall hazards). 
The texture of the cave walls could also be of interest to both scientists and engineers. High-resolution imaging would thus be of high importance. Measuring radiation and temperature will quantify the protection lava tubes offer future inhabitants.  A context video record memorializing the exploration of the cave is important for public awareness, offering context on the performance of the system, and potentially valuable information for the interpretation of lidar/radar data.

The identified instruments summarized in  Figure~\ref{fig:fig11} have strong flight heritage.
The radiation and thermal sensors are off-shelf flight-ready instruments. The optical cameras, however, will require substantial consideration due to the unique challenges of photographing what is very likely to be the largest cave tunnel ever documented. Factors such as lens F-number, the lens field-of-view (FOV), the chip sensitivity (ISO) and the power implications of lighting such an enormous scene are all in play. As an example, the image shown in  Figure \ref{fig:fig2} represents a result of an F3 lens, 24 mm FOV, an ISO of 51,200 and lighting from two 300 W-s strobes in a tunnel measuring 50 m wide and 20 m tall. The MTP tunnel vista will make the tunnel shown in  Figure \ref{fig:fig2} seem insignificant by comparison.

\subsubsection{Optical Instruments}
The cave’s pitch-black interior and lack of atmospheric scattering exclude natural illumination, requiring onboard lighting. Minimizing power and mass will require sensitive cameras, focused illumination, and fast (low f/$\#$) optics, though lower f/$\#$ reduces depth of field (DOF). A second novel challenge arises since LUX must image objects ranging from a few meters to over 100 meters away, requiring auto-focus to maintain image sharpness, particularly with larger apertures that improve light gathering but reduce DOF.  We propose two separate motors - one to control zoom and one to control autofocus. For situations where the DOF does not accommodate a target (e.g., a sharply sloping ceiling), multiple images can be stacked together to create a single in-focus image.

The Nüvü Cameras EMCCD (electron-multiplied CCD) will be used for both the Context and Stereo Camera sensors \footnote{The lidar being proposed, will be operating at 1550 nm, well beyond the limit of sensitivity of the camera (1,000 nm), and will not interfere with imaging.}. The gain of the camera can be adjusted to provide superior signal-to-noise (SNR) so that the combination of noise is orders of magnitude smaller than a single photon detection, making this camera ideal for the low-light cave environment. EMCCD provides superior sensitivity to ISO adjustment, amplifying the signal physically rather than magnifying both signal and noise during digitization. The Malin Space ECAM-IR3S will serve as the Long-Wave Infrared (LWIR) radiometer. 

Analytical modeling and Zemax OpticStudio ray-tracing were performed to determine the optical, illumination, and depth-of-field (DOF) requirements for the LUX imaging payload, assuming Lambertian cave walls with a 0.1 albedo and a target of 1,000 photons/pixel. The resulting identified camera and lens performance required to meet the mission needs are summarized in Table~\ref{Table:optical}. The context and stereo cameras will need custom lenses. The LWIR Radiometer can use a fixed COTS lens manufactured by Malin Space Systems.  

For the Context Camera, a 13.3mm lens (70.5° FOV) covers 100 m × 100 m at 100 m with 195mm resolution; moving at 10 m/s requires an integration time under 20 ms to avoid motion blur and a focused flash of 5.1 J (260 W) using NA 0.25 collection optics, while an f/2.8 aperture focused at 7 m yields a 3.3 m to infinity DOF that eliminates the need for autofocus. 
For the Stereo Cameras, achieving 1 cm resolution at 100 m requires a 260mm lens (2.1° FOV, 5.12 m × 5.12 m coverage) whose narrow 15 m DOF (93–108 m at f/5) necessitates autofocus. With a 200 ms exposure and a Ø50 mm lens, reaching ~1,000 photons/pixel requires 3.9 J (19 W) of optical power—achievable with 31 LEDs (31.7 W electrical input) at NA 0.25, or just 3 LEDs if collection optics are increased to NA 0.6—while adding a 3× zoom (86.7–260 mm) enables scanning 9 times faster with 1/9 the data at 30mm resolution. Finally, for the LWIR Radiometer, an $f=19mm$, $f/1.5$ lens (39.8° FOV) images a 57 m × 44 m area at 100 m with 179mm resolution, and focusing at 14 m provides a 6.85 m to infinity DOF that may allow a fixed-focus design with a COTS lens. 

Considering the full vehicle design, LUX’s stereo cameras will require a custom pan/tilt gimbal, along with zoom and autofocus mechanisms. The gimbal will enable panoramic imaging, while fixed six-LED ring illumination will support both zoom levels without additional moving parts. The LWIR camera could share the gimbal or remain fixed, depending on mission requirements, but will require thermal isolation from nearby heat sources. Radiation detectors will need unobstructed views of the cave ceiling and may be mounted either on the gimbal for directional sensing or directly to LUX’s main frame to reduce mass, cost, and thermal interference.

\begin{figure*}[t!]
\centering
\setlength{\tabcolsep}{10pt}
\renewcommand{\arraystretch}{1}
\begin{tabular}{cc}
    \includegraphics[width=.45\textwidth]{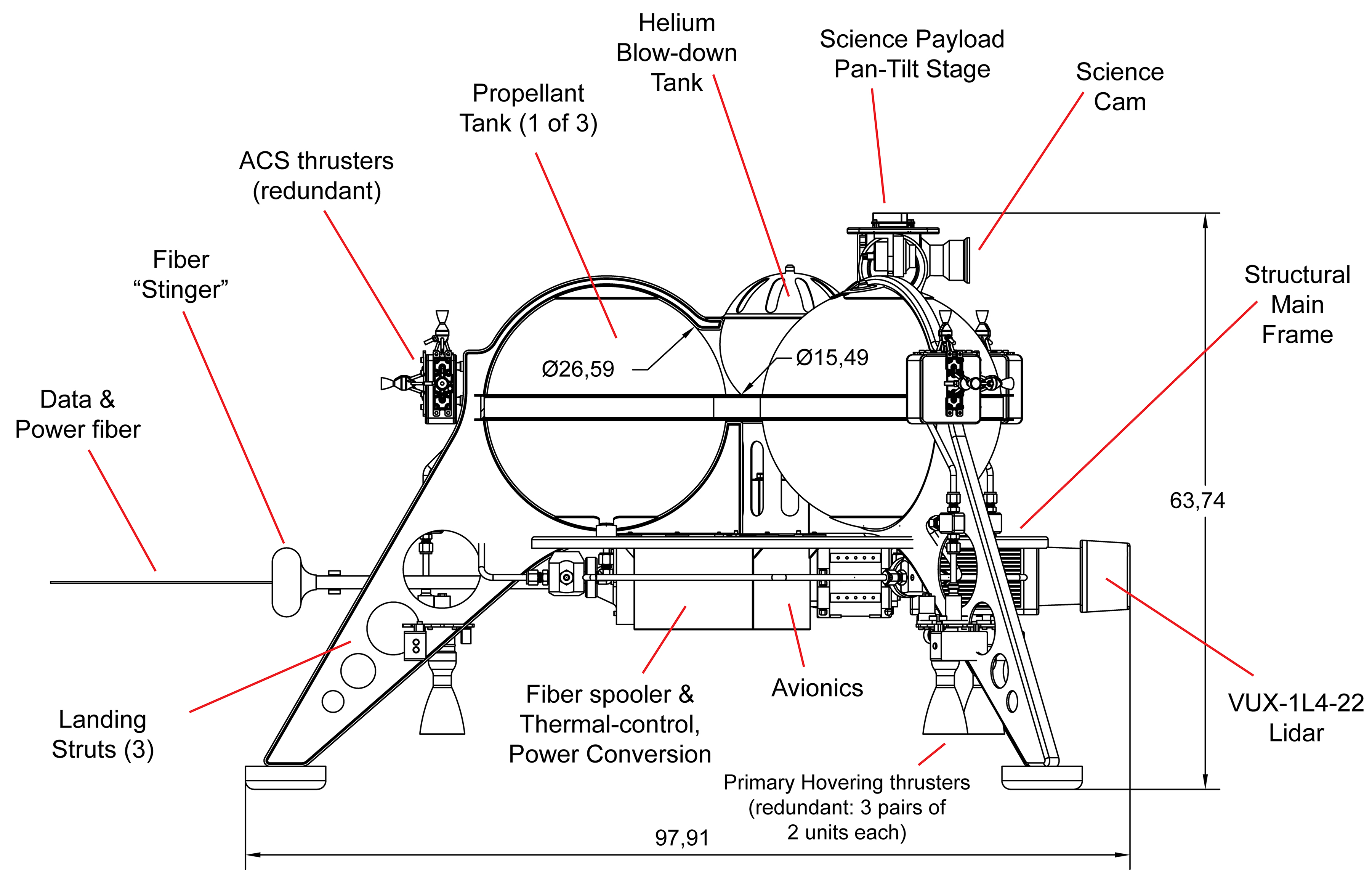} \hspace{0.05in}
&
    \includegraphics[width=.45\textwidth]{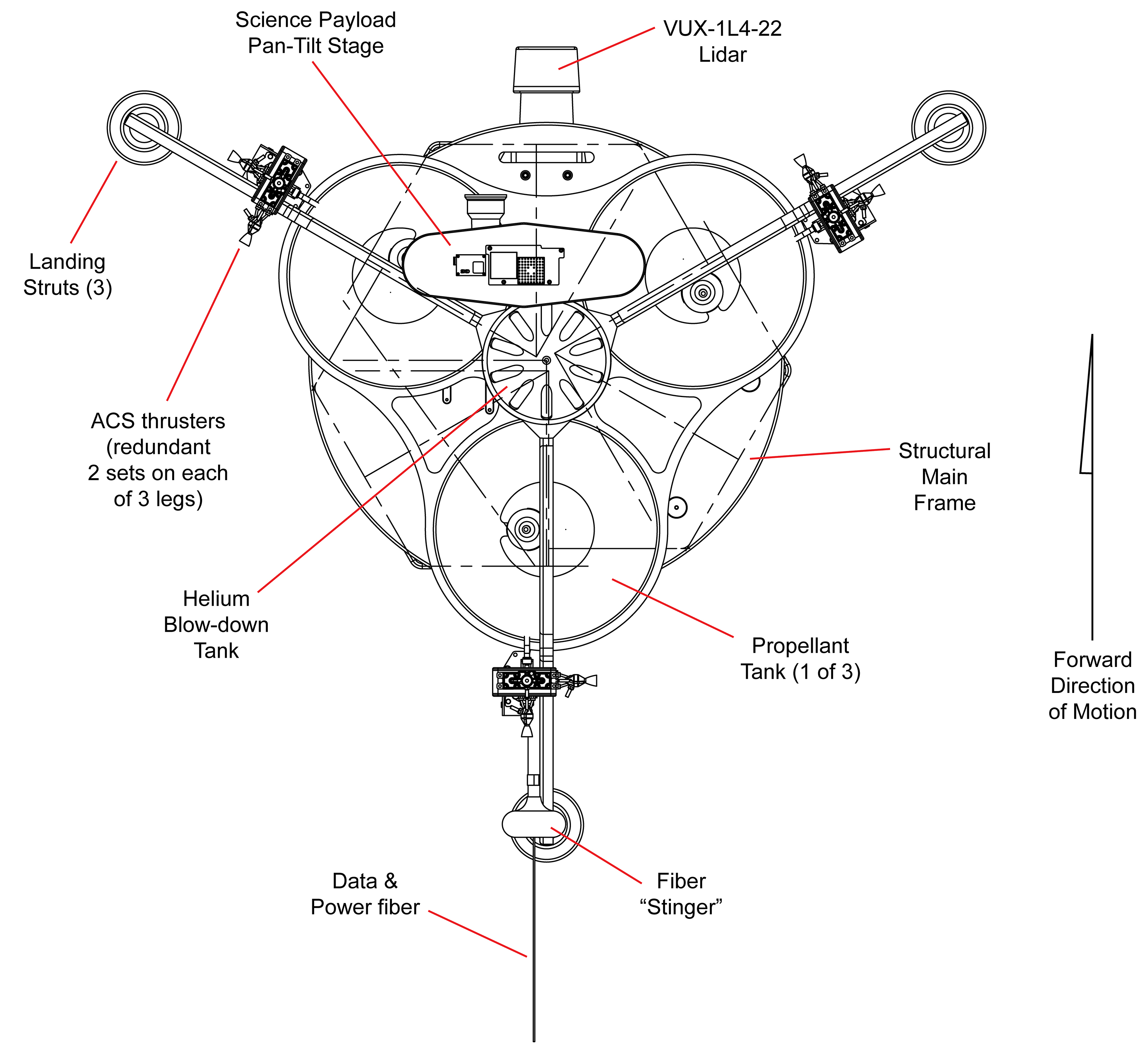}\\ \vspace{0.05in}
\end{tabular} \\ 
\caption{\footnotesize{\emph{Left)} Side view of ''Little'' LUX, a 50 kg (fully fueled) variant of the LUX architecture. Units are in centimeters.  Alternative, heavier class vehicles (100, 150, 200 kg) are also possible using the same architecture. \emph{Right)} Top view of ''Little'' LUX.  As indicated by the up arrow at right, there is a preferential direction of travel of the vehicle.  This is required to maintain the lidar scanner at the front of the vehicle and to have its beam clear all vehicle components. All thruster sets (primary hovering and attitude control) are redundant (two independent sets at each location). The ACS thrusters are used for control of horizontal motion.}} 
\label{fig:LUXschematic}
\end{figure*}

\subsubsection{Other Instruments}
The payload package as described enables a first-look characterization of a lunar cave, providing important baseline information relevant to exploration goals of NASA and private industry with a fairly minimal payload comprising COTS instruments. Here we briefly mention more sophisticated instrumentation that may be considered in the future.

An X-Ray Fluorimeter (XRF) could be used to better identify the elemental composition of the lava tube. Numerous XRFs have been developed by and for both NASA the ESA. 
A Boom-mounted thermometer enabling stand-off radiometry would be a powerful tool to remotely measure temperature. However, it is less efficient for cold objects and for objects of unknown emissivity. To complement the LWIR radiometer, a boom-mounted instrument could be used for a local ground-truth. This could comprise a small thermocouple pressed into the cave floor by a spring-loaded arm to ensure good physical contact in vacuum.

The stereo cameras could have additional wavelength sources included to enable multi-spectral imaging. Imaging at 405nm and 850nm, for example, could better inform the composition of the cave walls.  In addition to mineralogical applications, multi-spectral imaging could potentially be used for dust lofting measurements as different wavelengths will be returned with different efficiencies due to Mie scattering parameters. Monitoring thruster-induced regolith lofting and transport will inform cave exploration and assess potential dust interference with lidar and other sensors. Imaging in the visible and near-IR would be appropriate for micron to sub-micron sized regolith particles which may stay lofted the longest. This would be possible by increasing the number of LEDs in the ring illuminator. Given a baseline of 3 high-power 405-nm LEDs, this should be feasible. 

Depending on the mission goals, other instruments could be considered. For instance, if the cave were at high-latitudes, which may translate to lower internal temperatures that my trap volatiles such as water ice, neutron spectrometers sensitive to ice content may be considered. An example of such an instrument is the Mini-NS (Rick Elphic, NASA). The NIRVSS instrument (or similarly the OptiDrill) could also be used to hyper/multi-spectrally image the cave wall to better inform mineralogy and volatiles including $H_2 O$, $OH$, and $CO_2$. If hyperspectral imaging isn’t required, a Short-Wave Infrared (SWIR) spectrometer would be highly sensitive to Iron bearing minerals and water bands. Mass spectrometers could also be employed to seek out volatiles and other molecular species important to ISRU. Many suitable instruments of this type have been developed.  A thermoluminescence instrument could also be developed which could be used to determine the age/irradiation history of the cave walls. However, there have only been nascent inroads to the development of these types of instruments and their TRL is low. One limiting factor for all these instruments are their sizes and masses. Most have been developed with rovers in mind, which are more tolerant of larger, heavier instruments compared to LUX and other drones. 

\section{Preliminary Design of the LUX Vehicle}
\label{sec:design}
Figures \ref{fig:LittleLUX} and \ref{fig:LUXschematic} show the current 3D model and schematics for a 50 kg (wet mass) version of LUX vehicle. We are, however, currently targeting a 150 to 200 kg wet mass vehicle for the first LUX mission in order to provide an enhanced margin for success. Component models were created using SolidWorks for each of the elements for which we had specifications or were able to obtain STEP files. Other elements, such as the propellant tanks, were sized based on the results of simulator output and the propellant trade studies discussed in Section \ref{sec:MissionClosure} above. 

The design shown represents a stripped down, basic architecture that is missing a number of sub-systems that will ultimately need to be integrated for the flight vehicle, including thermal control systems; MLI thermal blankets; lander-LUX wireless local pre-flight (non-fiber) communications; a possible visual ground tracking system for the surface segment from the lander to the MTP skylight; and detailing of wire, pneumatics, fluid and propellant routing. In general, the results from the mission simulator clearly indicate that mission range and available science payload mass increase as we scale the LUX architecture upwards. Recent discussions with CLPS providers have indicated that we should limit our initial LUX design to 150 kg to allow for mission creep and unexpected mass additions that inevitably arise in flight vehicle development.

Further discussions with CLPS providers have verified that LUX will be able to be mounted directly on top of a lander, allowing for straight-forward mechanical or pyro release clamps prior to initiation of the LUX flight mission. This mounting arrangement allows the final LUX design to expand, if necessary, to the external diameter of lander without violating launch vehicle payload faring restrictions nor lander center of gravity envelope.

We have intentionally sought to maintain a low center of gravity in the LUX architecture. This provides for high tipping tolerance in the event that landing sites within the cave tunnel are not flat. Another distinctive feature of LUX is the fiber optic ``stinger''. This is a trumpet-shaped device with a wide radius of curvature at the end of a delivery tube leading from the onboard fiber spooler. The trumpet radius (both internal and external surfaces) maintains a bend radius that is within the safe limit for an approximately 500 micron core diameter silica waveguide needed for power transmission (the final multi-clad, armored fiber will be between 1.5 to 2 mm in diameter). The stinger further ensures that the exiting fiber never is allowed to be impinged by the exhaust flow from either the hovering or ACS thrusters.

Core system components form an irreducible mass-cost, which we estimate as follows:  \emph{i. Propellant}:  $\sim$ 20-100 kg to generate enough thrust to hover (on the moon) a total vehicle mass in the range $\sim$ 80-300 kg; 
\emph{ii. Propellant Tank}: The mass of a typical carbon epoxy pressure vessel with an aluminum liner is double the mass of the carbon fiber shell, estimated as: $\frac{3}{2} \rho_{cf}{\sigma_{cf}} P_c V_c$, where the density and tensile strength of carbon fiber are $\rho_{CF} \sim 1.5$ $g/cm^3$ and $\sigma_{cf} \sim 4$-7 GPa, respectively. Regulators/values add 1-2 kg; \emph{iii. Structural components}: The frame, thrusters, and landing gear typically account for 15 $\%$ of a vehicle's dry mass;  \emph{iv. Onboard Sensors and Systems:} We budget a few kilograms for onboard avionics and communications. Guidance Navigation and Control (GNC) in the cave will require spatial navigation sensors (e.g., lidar) which we estimate (based on our experience with terrestrial autonomous systems \cite{StoneChap10}) can be 5-10 kg. \emph{v. Fiber Spooler and Fiber}: 1 km of 400 micron clad silica fiber, of density 2$g/cm^3$,  is $\sim$0.3 kg.  The spooler itself would be $\sim$2 kg. Fiber spooler cooling may be required early in the mission due to scattering power losses concentrated in the spooler. Rather than consider this waste heat, we will explore regenerative cooling that uses reclaims spooler waste heat for thermal management. We anticipate cooling systems to add $\sim$2-4 kg to the mass budget; \emph{vi. Optical-to-electric conversion}: We estimate that between 100 to 200 watts of transmitted optical power will run avionics, navigation sensors, and science instruments; based on lab tests at Stone Aerospace \cite{spindle}; we estimate the optics and photovoltaics mass at a few kgs. 

\section{Impact and Alignment of the LUX Mission}
\label{sec:impact}
LUX could enable the first robotic lunar lava tube exploration mission—the first exploration of a cave off-world. Scientifically, these pristine underground environments are expected preserve a record of what the solar system was like billions of years ago, and as such, LUX could lead to unprecedented scientific discoveries and critical insights into the Moon’s geological history, Earth-Moon and Solar System formation \cite{MoonDiver,whittaker2021skylight} and pave the way to astrobiology discoveries in Martian Caves \cite{PotentialOfCaves, astrobio}.
On the exploration front, the LUX mission would collect critical data needed to establish the feasibility for future crewed lunar cave habitats as well as pave the way for more complex robot and even human cave exploration missions on the moon and eventually on Mars. 

The LUX mission and the R$\&$D that will be required to enable it, will also go towards addressing a variety of NASA identified gaps, Artemis, and Moon-to-Mars goals. The Artemis program has resulted in the promulgation of explicit objectives and guidelines, including the Moon to Mars Architecture \cite{merancy2025m2madd}; the 2026 Civil Space Shortfall Ranking; and the Moon Base \cite{nasa2026moonbase}: Igniting Progress report. These all focus on pragmatic hardware, mobility, and power solutions to enable construction and safe occupancy of sustained crewed lunar bases. 
The LUX mission architecture could eventually also enable Mars-coptor exploration of Martian caves (of particular interest for astrobiology) and other non-line of sight locations on Mars. This approach aligns with NASA’s Moon to Mars strategy \cite{merancy2025m2madd} which establishes a blueprint for sustained human presence and exploration across the solar system, treating the Moon as a proving ground to develop capabilities and practice for future Mars missions. 

\subsection{Lunar Exploration}
NASA’s blueprint for sustained human presence and exploration builds directly on the Artemis missions, which aim to return humans to the Moon and conduct unique science. Rather than repeating earlier lunar landings, this campaign targets more challenging locations, such as permanently shadowed craters that may contain resources needed to enable sustaining lunar presence. Both the LUX mission and it's enabling technologies support NASA's lunar return and Moon Base goals by enabling robotic precursor reconnaissance, non-line-of-sight power and communications, and access to extreme lunar environments. 

LUX serves as an autonomous robotic precursor to crewed exploration and habitation in planetary caves, which provide natural protection from surface hazards. LUX would gather strategic data such as: extremely detailed 3D maps of the complete morphology of the skylight, entrance shaft, breakdown mountain transition, and main tunnel characteristics and ceiling structural stability. This would identify potential structural hazards, providing critical site assessments before astronauts are deployed. Additionally, with this data civil engineering analyses become possible at very high fidelity to enable e.g., the design of modular pit entry and egress systems for both personnel and heavy equipment. In this way, the LUX mission directly supports Moon Base habitation expansion, addressing identified Moon Base Functional gaps \cite{nasa2026moonbase} FN-A-103 L and FN-A-401 L, as well as Moon-to-Mars \cite{merancy2025m2madd} Science Enabling (SE) and Transportation and Habitation (TH) goals: TH-3 $\&$ TH-4 for supporting safe habitation systems, and SE-5 $\&$ TH-9 for optimizing human-robotic exploration and 

By reaching subsurface zones that planned surface missions cannot access, the LUX mission could advance Moon Base science objectives and resource-identification functional gaps, as well as Moon-to-Mars Lunar and Planetary Science (LPS) goals. Since the lunar cave environment is expected to preserve a record of what the Moon and solar-system were like billions of years ago, the data LUX collects could advance our understanding of lunar volcanic history (LPS-1) and subsurface regolith and geology (LPS-2). Subsurface sampling (FN-U-302 L) could be used to recover virgin regolith samples which capture a snapshot of early solar system formation in support of LPS-1 and Moon-to-Mars Heliophysics Science (HS) Goal 2. LUX can also search for potential trapped volatile deposits believed to be present in polar lava caves. This would support FN-U-103 L, LPS-3 and Applied Science (AS) goal 3. Far from skylight entrances where meteoroids and asteroids may have deposited organics, LUX can perform null life-detection measurements to establish planetary protection ground truth and inform habitability studies (LPS-4). 

Operating in total darkness hundreds of meters beneath the lunar surface, in an environment even darker and more remote than PSRs, LUX addresses critical technology, applied science, infrastructure, and operational gaps. LUX's ultra-thin, self-deployed fiber-optic tether used for either high-bandwidth communications or high-energy laser power transmission, could enable persistent power delivery and communications in lunar surface non-line-of-sight environments. This architecture addresses Lunar Infrastructure (LI) gaps in mobile power distribution (LI-1), real-time surface-to-Earth data relay (LI-2), and high-speed communications between lunar surface assets, lunar bases, and Earth (FN-C-103 L), while providing persistent power to rovers, mobility platforms, and deployed utilization equipment where solar power is unavailable (FN-P-401 L). Given the shared harsh, dark environmental conditions of lunar lava tubes and PSRs, LUX’s PoF, mobility, and AI/ML-enhanced autonomous exploration technologies are directly applicable to Moon Base surface operations in cryogenic PSRs, supporting rover and mobility platform operations (LI-6) and local unpressurized surface mobility (FN-M-304 L). Furthermore, LUX’s real-time 3D SLAM and autonomous navigation capabilities address exploration challenges in communications-denied environments (LI-3) and support lunar south pole positioning, navigation, and timing (PNT) services where line-of-sight communications are restricted (FN-C-201 L). Finally, LUX’s use of green, non-polluting propellants is designed to prevent exhaust byproducts from contaminating pristine subsurface environments, supporting the Moon-to-Mars Operations Goal of minimizing disturbances to local environments (OP-12).

\subsection{Mars-Forward Approach}
\begin{figure}[t]
\centerline{\includegraphics[width=0.48\textwidth]{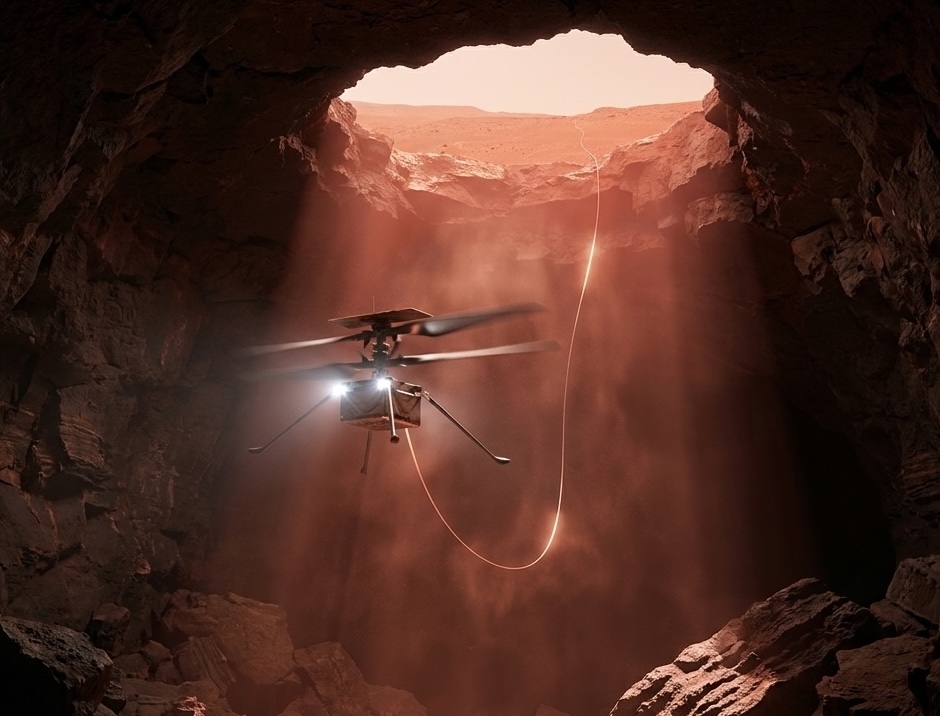}}
\caption{\footnotesize{Artistic depiction of a power-over-fiber enabled Mars-coptor exploring a cave on Mars. }}
\label{fig:marscoptor}
\end{figure}
Beyond its lunar exploration objectives, the LUX mission offers significant value as a technology demonstrator for future Mars exploration, directly supporting broader Moon-to-Mars Mars Infrastructure (MI) and exploration goals. LUX's autonomous lidar- and radar-based navigation capabilities, combined with a fiber-optic tether for communication and power delivery, could be adapted to a Mars helicopter equipped with an optical-to-electrical power conversion module. Such a system would enable non-line-of-sight exploration of Martian caves and other non-line-of-sight environments inaccessible to conventional surface vehicles (Figure ~\ref{fig:marscoptor}). In some respects, flight operations on Mars may be less constrained than on the Moon. Whereas the lunar vacuum necessitates onboard propellant for propulsion, resulting in relatively short flight durations, the Martian atmosphere enables electrically powered rotorcraft, eliminating the need for chemical propellant and allowing flight durations limited primarily by battery capacity. Between flights, the vehicle could land and recharge through persistent power delivery via the fiber-optic tether, enabling repeated exploration sorties as well as dramatically extending sub-surface Martian exploration penetration beyond the range of a helicopter onboard battery. Ultimately, LUX would establish and validate key technologies for autonomous subsurface exploration, providing a direct pathway from lunar technology demonstration to future robotic reconnaissance and human exploration of Mars, thereby advancing NASA's broader Moon-to-Mars objectives for instance MI-1, MI-2, TH-10.

\section{Conclusions and Outlook}
\label{sec:conclusion}
This paper outlines a viable engineering path forward to the first extraterrestrial cave exploration mission. LUX is an ``exploration leads science'' mission to conduct kilometer plus explorations into a lunar cave. This would directly contribute to the Artemis program while also conducting ground-breaking exploration and science. 
It is clear that the current Artemis and Moon Base programs have ignited a renewed momentum in space exploration with unprecedented enthusiasm across the community. The LUX mission not only plays a role in current NASA programs but would pave the way to entirely new missions - exploration of extraterrestrial caves speaks to our deepest instinct for discovery, offering a compelling narrative with broad public appeal.  These missions, beyond the surface, will inspire the new generation as we explore entirely uncharted places. 

We anticipate that remaining technical and mission development could be completed within a few years time scale \emph{if} funding were available. We comment here briefly on the required efforts. 

\vspace{0.08in}
\noindent
\emph{Ongoing Work}: 
The greatest uncertainty and challenge to LUX mission closure lies in identifying a green propulsion system that meets mission performance requirements without compromising the pristine environment of the cave. This is currently the focus of a NIAC Phase I study \cite{NIAC}. Preliminary results indicate that power-over-fiber could be used to enhance mission duration and enable the mission as described in Section~\ref{subsec:propTradeStudy}. The question then becomes one of the mass and power requirements associated with the lander-based supporting infrastructure (e.g., a laser system). These requirements, in turn, determine whether LUX can be realized in the near term as a CLPS-delivered mission or must await the development of more extensive lunar surface infrastructure. The answer will depend, at least in part, on the site selection.

Depending on their location, impact-induced melt caves in polar regions could act as cold traps, sequestering volatiles while potentially offering more accessible environments than PSRs. In this scenario, it is particularly important to ensure that propulsion byproducts do not introduce chemical backgrounds that could compromise volatile identification. Inert cold-gas thrusters (e.g., $N_2$) would therefore be ideal from a contamination standpoint, although their low specific impulse $\Isp$ may limit mission feasibility. However, if these caves are relatively small, the reduced mobility requirements may make such a propulsion system viable.
In contrast, Mare caves (like the MTP) are generally larger structures whose exploration may be of greater interest for future human habitation and investigations of lunar geology and volcanism. In this context, green monopropellans may be suitable, although it still remains important to avoid un-reacted propellants that, in the event of an accident, could become trapped within the cave and lead to persistent contamination. As discussed in Section \ref{subsec:propTradeStudy}, further development is required to advance the TRL of green monopropellant thrusters capable of sustaining hover at the requisite vehicle mass under lunar gravity. However, based on direct discussions with industry, we anticipate that the necessary technological maturation is achievable within a year (and which would be enhanced by power-over-fiber), enabling the realization of the LUX mission in the near term.   

\vspace{0.08in}
\noindent
\emph{Additional Required Work}: In addition to advancing the TRL of high-thrust green monopropellant thrusters, several complementary studies are required to mature the LUX mission concept and establish its feasibility. This includes augmenting the existing AUV autonomy framework described in Section~\ref{sec:MissionTech} with edge machine learning methods to reduce response latency and minimize propellant consumption associated with hovering during post-scan processing. Edge computing approaches and AI models trained on a combination of data acquired from terrestrial caves (including scaled experimental environments) and synthetic datasets generated through numerical simulations will be investigated. The ultimate objective is to quantify the extent to which safe and reliable autonomous path planning can be achieved despite incomplete or imperfect training data. This effort would also include the numerical modeling, simulation, and experimental characterization of plume–dust interactions within confined environments representative of lunar pits and caves. These investigations are beyond the scope of the present paper and will be addressed in future work. Other required work includes identifying optimal fiber cladding for the lunar environment and flight qualifying certain instruments discussed in Section~\ref{sec:InstrumentPayload}.  We emphasize that, based on the preliminary feasibility assessment presented in this paper, none of the remaining areas of investigation are expected to reveal fundamental barriers to mission feasibility.

\vspace{0.08in}
\noindent
\emph{Possible Supporting Work}:
Additional remote sensing observations could inform and refine site selection for future LUX missions. While we have identified MTP as a compelling target for an inaugural LUX-1 mission, we envision a broader exploration campaign in which the same technology is deployed across a variety of lunar (and eventually Martian) pits. Our emphasis on MTP in this study is motivated largely by the availability of remote sensing data (e.g., \cite{Carrer2024}), which provide valuable constraints on pit geometry and facilitate mission design and operational planning. This case study underscores the value of complementary remote sensing investigations in reducing mission uncertainties and informing the selection of future exploration targets.

\vspace{0.1in}
LUX represents a \underline{bold} exploration mission with the potential to inspire the public, deliver transformation science, and provide strategically important data in support the the Moon Base effort. With the accelerating pace of the Artemis program and the growing commitment to establishing a sustained human presence beyond Earth, now is the time to invest in the technologies needed to access and explore the \emph{next frontier} of lunar exploration: \emph{the lunar subsurface}. LUX offers a timely opportunity to open this largely unexplored domain while laying the groundwork for future scientific investigations and human habitation

\begin{acknowledgments}
For useful discussion and related collaboration we thank the following indviduals: Justin Smith, Vickie Siegel, Nate Wright, Mitch Richburg, Max Witek, at Stone Aerospace; Chris Flesher at Sunfish Inc; Bjorn Harink, Justin Myles at Leiden Measurement Systems;  Amy Williams the University of Florida; Pat McGovern at LPI, Troy Howe at Howe Industries; and Laura Kerber at JPL. This work is supported by funding from the Astraeus Space Institute at the University of Florida, Gainsville; a NASA Phase I NIAC Grant (80NSSC26K0825); and Stone Aerospace IR$\&$D 
\end{acknowledgments}

\bibliography{bib}
\bibliographystyle{utphys}

\end{document}